\documentclass[11pt]{article}
\usepackage[utf8]{inputenc} 
\usepackage[T1]{fontenc}
\usepackage{microtype}

\ifdefined\TimesFont
  \usepackage{newtxtext,newtxmath}
\fi

\usepackage[a4paper,margin=1in]{geometry}
\usepackage{setspace}
\ifdefined\ParSkip
  \usepackage{parskip}
\else
\fi

\usepackage{amsmath,amssymb,amsthm}
\usepackage{mathtools}
\usepackage{bm}
\usepackage{mathrsfs}
\usepackage{stmaryrd}
\usepackage{nicefrac}
\usepackage{xparse}

\usepackage{graphicx}
\usepackage{xcolor}
\usepackage{float}
\usepackage{booktabs}
\usepackage{array}
\usepackage{multirow}
\usepackage{ragged2e}
\usepackage{enumitem}

\usepackage{tikz}
\usetikzlibrary{
  arrows.meta,
  positioning,
  calc,
  shapes.geometric
}
\usepackage{subcaption}

\usepackage{authblk}
\usepackage[ruled,vlined]{algorithm2e}

\usepackage{verbatim}
\usepackage{comment}
\usepackage{listings}

\usepackage[round,authoryear]{natbib}
\usepackage{xr-hyper}
\usepackage[
  colorlinks=true,
  citecolor=blue,
  urlcolor=blue,
  linkcolor=blue
]{hyperref}

\usepackage{fancyhdr}
\usepackage{titlesec}
\ifdefined\chapter
  \titleformat{\chapter}[display]
    {\normalfont\Huge\bfseries}
    {\chaptername\ \thechapter}
    {20pt}
    {\Huge}
  \titlespacing*{\chapter}{0pt}{-20pt}{40pt}
\fi

\theoremstyle{plain}
\newtheorem{theorem}{Theorem}[section]
\newtheorem{lemma}[theorem]{Lemma}
\newtheorem{corollary}[theorem]{Corollary}
\newtheorem{proposition}[theorem]{Proposition}

\theoremstyle{definition}
\newtheorem{definition}[theorem]{Definition}
\newtheorem{example}[theorem]{Example}

\theoremstyle{remark}

\theoremstyle{definition}
\newtheorem*{assumption*}{\assumptionnumber}
\providecommand{\assumptionnumber}{}



\NewDocumentCommand{\ind}{g}{%
  \IfNoValueTF{#1}
    {\mathbf{1}}
    {\mathbf{1}_{\{#1\}}}%
}

\makeatletter
\newcommand*\rel@kern[1]{\kern#1\dimexpr\macc@kerna}
\newcommand*\widebar[1]{%
  \begingroup
  \def\mathaccent##1##2{%
    \rel@kern{0.8}%
    \overline{%
      \rel@kern{-0.8}\macc@nucleus\rel@kern{0.2}%
    }%
    \rel@kern{-0.2}%
  }%
  \macc@depth\@ne
  \let\math@bgroup\@empty
  \let\math@egroup\macc@set@skewchar
  \mathsurround\z@
  \frozen@everymath{\mathgroup\macc@group\relax}%
  \macc@set@skewchar\relax
  \let\mathaccentV\macc@nested@a
  \macc@nested@a\relax111{#1}%
  \endgroup
}
\makeatother

\title{Graphical Multiple Testing with
\texorpdfstring{$k$}{k}-FWER Control:\\
A Compatibility-Based Closure Framework}

\author[1]{Wenge Guo\thanks{Author e-mail addresses: wenge.guo@njit.edu; li.he@merck.com}}
\author[2]{Li He}

\affil[1]{Department of Mathematical Sciences, New Jersey Institute of Technology, Newark, NJ, USA}
\affil[2]{Biostatistics and Research Decision Sciences, Merck \& Co., Inc., West Point, Pennsylvania, USA}
\date{}

\begin{document}
\maketitle

\begin{abstract}
Graphical multiple testing expresses scientific
priorities through hypothesis weights and
prespecified rules for redistributing significance
weight. We develop a compatibility-based framework
for constructing graphical procedures with strong
generalized familywise error rate ($k$-FWER)
control under arbitrary dependence.
Compatibility requires every nonrejected
intersection to contain at most $k-1$ selected
indices, equivalently requiring the associated
closed-testing upper bound on false rejections
to be at most $k-1$.
Sequential addition and ordered-prefix selection
provide explicit rules for choosing compatible
rejection sets.
Sequential addition recovers ordinary closed
testing at $k=1$ and, in increasing-$p$ order,
contains the Guo--Rao rank-based rejection set
for the same local tests, with strict inclusion
possible for graphical tests.
We also characterize weighted generalized Holm
comparisons as necessary and sufficient for
prefix compatibility.
Combining graphical weights with weighted
generalized Bonferroni local tests permits
exact recursive pruning through weight
monotonicity.
For directed forests, including fallback chains
and graphs with zero initial weights, we derive
an exact polynomial-time dynamic program
that preserves the sequential-addition output.
Worked examples illustrate the procedures
and demonstrate potentially nonnested rejection
sets relative to existing graphical methods.
\end{abstract}


\section{Introduction}
\label{sec:introduction}

Multiple testing problems often involve
scientific priorities among treatment
comparisons, endpoints, or stages of
an investigation.
Graphical procedures express these priorities
through initial hypothesis weights and
prespecified rules for redistributing
significance weight.
The weighted closure and consonance framework
of \citet{hommel2007powerful} provides
a theoretical foundation for the graphical
procedures of \citet{bretz2009graphical}.
A related recycling framework was developed
by \citet{burman2009recycling}.
These approaches combine interpretable
testing strategies with strong control
of the familywise error rate (FWER),
the probability of making at least
one false rejection.

Subsequent developments extend the graphical
framework through alternative local tests,
graph structures, and study designs.
Examples include weighted Simes and
parametric tests
\citep{bretz2011graphical,lu2016graphical,
xi2017unified}, chain and entangled
constructions
\citep{millen2011chain,maurer2013memory},
and symmetric or optimized graphs
\citep{XiBretz2019,zhan2022optimizing}.
Applications encompass multiple endpoints,
primary and secondary hypotheses,
adaptive and group sequential designs,
and structured hypothesis families
\citep{bretz2011test,maurer2011multiple,
sugitani2013partition,maurer2013group,
kordzakhia2013superchain,qiu2026graphical}.
Dependence assumptions vary with the local
tests; Bonferroni-based graphical procedures
provide strong FWER control under
arbitrary dependence.

When a limited number of false rejections
can be tolerated, an alternative criterion
is the generalized familywise error rate,
or $k$-FWER: the probability of making
at least $k$ false rejections.
The choice of $k$ reflects the scientific
consequences of erroneous decisions,
with $k=1$ recovering ordinary FWER.
For example, in early-stage biomarker screening,
promising candidates undergo subsequent
validation, and allowing a small number
of false selections may be acceptable.
In this setting, $k$-FWER control limits
the probability of selecting at least
$k$ biomarkers having no true association
with the outcome.
Throughout this paper, control means
strong control under every configuration
of true and false null hypotheses.

Foundational developments include generalized
Bonferroni and stepdown procedures
\citep{lehmann2005generalizations},
stepup constructions
\citep{romano2006stepup,sarkar2007stepup},
and resampling-based methods
\citep{romano2007control,romanowolf2010}.
Augmentation provides another route:
adding at most $k-1$ rejections to an
FWER-controlling procedure preserves
$k$-FWER control at the same level
\citep{vanderlaan2004augmentation}.
For graphical testing,
\citet{robertson2020graphical} develop
augmented and generalized procedures.
The former augments ordinary graphical
FWER testing, whereas the latter adapts
the stepdown construction of
\citet{romanowolf2010}, accounting for
the possibility that up to $k-1$
earlier rejections concern true nulls.

Intersection-based methods provide a
complementary perspective.
The generalized closure construction of
\citet{guo2010stepwise} uses component
$p$-value ranks to determine which local
intersection rejections are required for
each elementary rejection.
The closed-testing framework of
\citet{goeman2011multiple} provides
simultaneous upper bounds on the number
of false rejections in selected sets.
We use a compatibility formulation of
these bounds to construct elementary
selection rules and derive exact
graphical implementations.

A rejection set is \emph{compatible at
order $k$} if every intersection containing
at least $k$ selected indices is locally
rejected.
Equivalently, every nonrejected intersection
contains at most $k-1$ selected indices.
As established in Section~\ref{sec:k-closure},
this condition is equivalent to requiring
the associated closed-testing upper bound
on false rejections to be at most $k-1$.
Its strong-control argument is direct:
at least $k$ false rejections force
local rejection of the intersection
of all true null hypotheses.
Valid level-$\alpha$ local tests therefore
yield strong $k$-FWER control, simultaneously
over all compatible rejection sets.

Compatibility specifies permissible sets,
but a procedure must also determine
which set to select.
For $k=1$, the unique largest compatible
set is the ordinary closed-testing
elementary rejection set
\citep{marcus1976closed}.
For $k>1$, several inclusion-maximal
compatible sets may exist, and their
union need not be compatible.
We resolve these choices through a
specified ordering reflecting scientific
priorities or observed evidence.
Sequential addition accepts a candidate
whenever compatibility is preserved,
skipping blocked candidates and continuing.
Ordered-prefix selection instead stops
at the first blocked addition.
Both yield strong $k$-FWER control
for any measurable ordering.
Without additional eligibility restrictions,
sequential addition at $k=1$ recovers
ordinary closed testing independently
of the ordering.

Our principal application combines these
selection rules with graphical weights
and weighted generalized Bonferroni
intersection tests.
Each local test rejects when at least
$k$ positive-weight components cross
their respective thresholds.
The graph specifies the local weight
allocations, while compatibility governs
the elementary rejections.
Together with the testing order, these
ingredients define a graphical procedure
with strong $k$-FWER control under
arbitrary dependence.

A central contribution is the exact
implementation of compatibility checks.
We first isolate the constraints newly
activated by a proposed addition.
Monotone graphical weights then yield
local $k$-consonance: any $k$ components
crossing their thresholds continue to
support local rejection in every smaller
intersection containing them.
This property permits exact recursive
pruning for general graphs, although
the worst-case cost remains exponential.
For directed forests, including fallback
chains, a retained node's weight depends
only on its nearest retained ancestor.
This representation yields an exact
dynamic program with polynomial
worst-case complexity.

We also establish connections with
existing multiple testing procedures.
Compatibility uses only local intersection
decisions and does not require elementary
$p$-values.
When $p$-values are available, sequential
addition in increasing-$p$ order contains
the Guo--Rao rank-based rejection set
constructed from the same local tests;
the inclusion can be strict even for
graph-generated weighted tests.
We further characterize weighted generalized
Holm comparisons as necessary and sufficient
for prefix compatibility and represent
an ordered stopping procedure through
local tests valid under arbitrary dependence.
Examples comparing our method with the
graphical procedures of
\citet{robertson2020graphical} demonstrate
distinct selection mechanisms and
potentially nonnested rejection sets.

Sections~\ref{sec:k-closure}
and~\ref{sec:constructing-procedure}
develop compatibility and the elementary
selection rules.
Section~\ref{sec:graphical} introduces
the graphical procedures.
Sections~\ref{sec:exact-checks}
and~\ref{sec:tree-dp} establish exact
recursive and dynamic-programming
implementations.
Sections~\ref{sec:existing-methods}
and~\ref{sec:case-studies} examine
connections with existing methods
and illustrative comparisons.
Section~\ref{sec:discussion} concludes.
All proofs are collected in
Appendix~\ref{app:proofs}.

\section{The Compatibility-Based
\texorpdfstring{$k$}{k}-Closure Principle}
\label{sec:k-closure}

Let $\Theta$ be the parameter space and
let $\mathcal M=\{1,\ldots,m\}$ index
elementary null hypotheses
$H_1,\ldots,H_m$, viewed as subsets of
$\Theta$.
Fix $1\le k\le m$ and $\alpha\in(0,1)$.
For a subset $S\subseteq\mathcal M$,
let $|S|$ denote its cardinality.
For each nonempty $S$, define the
intersection hypothesis
\[
H_S=\bigcap_{i\in S}H_i.
\]
When $|S|\ge k$, let $\phi_S\in\{0,1\}$
denote a measurable local test decision,
with $\phi_S=1$ indicating rejection
of $H_S$.
The construction does not require local
tests for subsets smaller than $k$.

For a parameter configuration $\theta\in\Theta$,
write
\[
T(\theta)=\{i\in\mathcal M:\theta\in H_i\}
\]
for the true-null index set.
An \emph{elementary rejection} is the rejection
of an individual hypothesis $H_i$, as distinct
from the local rejection of an intersection $H_S$.
An elementary rejection rule returns
a measurable set $R\subseteq\mathcal M$,
where $i\in R$ means that $H_i$ is rejected.
For a fixed configuration $\theta$, an
\emph{elementary error event} is a false
rejection $\{i\in R\}$ with $i\in T(\theta)$.
The number of such errors is
$V_\theta=|R\cap T(\theta)|$, and the
$k$-FWER error event is $\{V_\theta\ge k\}$.
The rule strongly controls the $k$-FWER at
level $\alpha$ if
\[
\sup_{\theta\in\Theta}
\Pr_\theta\{|R\cap T(\theta)|\ge k\}
\le\alpha.
\]

Whenever elementary $p$-values are used,
assume that each $P_i$ is measurable,
takes values in $[0,1]$, and satisfies
\begin{equation}
\label{eq:marginal-validity}
\Pr_\theta(P_i\le t)\le t,
\qquad
t\in[0,1],\quad \theta\in H_i.
\end{equation}
We refer to \eqref{eq:marginal-validity}
as \emph{marginal validity}.
It imposes no restriction on the joint
dependence among the $p$-values.
The general principle below does not
require elementary $p$-values; it uses
only valid local intersection tests.

\subsection{From Conventional Closure to Compatibility}

Conventional closed testing
\citep{marcus1976closed} starts with
a level-$\alpha$ local test of every
nonempty intersection.
Its elementary rejection set is
\[
R_{\mathrm{closed}}
=
\left\{
i\in\mathcal M:
\phi_S=1
\text{ for every }S\subseteq\mathcal M
\text{ containing }i
\right\}.
\]
Thus, rejecting $H_i$ requires local
rejection of every intersection
containing it.

Equivalently, $R_{\mathrm{closed}}$
is the unique largest set satisfying
\[
|S\cap R|\ge1
\quad\Longrightarrow\quad
\phi_S=1
\qquad
\text{for every nonempty }S.
\]
Indeed, every set satisfying this
condition is contained in
$R_{\mathrm{closed}}$, which itself
satisfies the condition.
Here, ``largest'' means containing
every other set with the stated property.

This formulation identifies the decision
constraint underlying ordinary closure:
a nonrejected intersection cannot contain
any elementary rejection.
For $k$-FWER control, the corresponding
constraint permits at most $k-1$
elementary rejections within each
nonrejected intersection.

\begin{definition}[Compatibility]
\label{def:compatibility}
Fix the local decisions $\phi_S$ for
$S\subseteq\mathcal M$ with $|S|\ge k$.
An elementary rejection set
$R\subseteq\mathcal M$ is
\emph{compatible at order $k$} if
\begin{equation}
\label{eq:compatibility}
|S\cap R|\ge k
\quad\Longrightarrow\quad
\phi_S=1
\qquad
\text{for every }S\subseteq\mathcal M
\text{ with }|S|\ge k.
\end{equation}
Equivalently,
\begin{equation}
\label{eq:nonrejection-constraints}
|S\cap R|\le k-1
\qquad
\text{for every }S\subseteq\mathcal M
\text{ with }|S|\ge k
\text{ and }\phi_S=0.
\end{equation}
\end{definition}

Throughout this paper, a \emph{permissible rejection set}
means a set compatible at order $k$ with the
specified local decisions.
Thus, ``permissible'' refers to the compatibility
constraints, rather than to a separate
error-control criterion.

The set $R$ lists the proposed elementary
rejections, whereas $S$ indexes a local
intersection test.
The quantity $|S\cap R|$ counts how many
proposed rejections belong to that
intersection.
Compatibility requires all these counts
to respect the constraints imposed by
nonrejected intersections.

For example, when $k=2$, a nonrejected
$H_{\{1,2,3\}}$ permits at most one
rejection among $H_1,H_2,H_3$.
It does not specify which component
may be selected.
Conversely, rejection of
$H_{\{1,2,3\}}$ does not by itself
justify rejecting two components:
if $\phi_{\{1,2\}}=0$, rejecting both
$H_1$ and $H_2$ remains prohibited.

Compatibility therefore constrains the
combined elementary decisions.
It does not interpret a nonrejected
intersection as an established true
hypothesis.

\subsection{Strong \texorpdfstring{$k$}{k}-FWER Control}

Compatibility links the event of at least
$k$ false rejections to local rejection
of the intersection of all true nulls.

\begin{theorem}[Compatibility-based $k$-closure principle]
\label{thm:control}
Suppose that, for every
$S\subseteq\mathcal M$ with $|S|\ge k$,
the local test satisfies
\[
\Pr_\theta(\phi_S=1)\le\alpha
\qquad
\text{for every }\theta\in H_S.
\]
Any measurable elementary rejection rule
whose output satisfies
\eqref{eq:compatibility} for every
realization strongly controls the
$k$-FWER at level $\alpha$.
\end{theorem}

For a fixed configuration $\theta$, write
$T=T(\theta)$.
If $|T|\ge k$, compatibility gives
\[
\{|R\cap T|\ge k\}\subseteq\{\phi_T=1\}.
\]
Local validity therefore supplies the
probability bound without an additional
multiplicity adjustment across intersections.
Dependence assumptions enter only through
the validity of the chosen local tests.

\paragraph{Simultaneous validity and selection.}
The same argument applies simultaneously
to every compatible rejection set.
On the event $\{\phi_T=0\}$, all such sets
contain at most $k-1$ true nulls.
This event has probability at least
$1-\alpha$ when $|T|\ge k$; when $|T|<k$,
the conclusion holds automatically.
Consequently, for a fixed valid family
of local tests, one may compare compatible
outputs from several orderings and select
among them using the data without losing
$k$-FWER control.
The selected output must remain compatible;
a union of compatible sets need not be.

\paragraph{Connection with closed-testing bounds.}
Compatibility also has an exact interpretation
through simultaneous false-rejection bounds
from closed testing
\citep{goeman2011multiple}.
For this comparison, extend the local decisions by
\[
\widetilde\phi_S=
\begin{cases}
\phi_S, & |S|\ge k,\\
0, & |S|<k,
\end{cases}
\]
including $\widetilde\phi_\varnothing=0$.
For nonempty $I\subseteq\mathcal M$, let
\[
\widetilde\phi_I^{\mathrm{cl}}
=
\prod_{S:\,I\subseteq S\subseteq\mathcal M}
\widetilde\phi_S
\]
be its ordinary closed-testing decision,
and set
$\widetilde\phi_\varnothing^{\mathrm{cl}}=0$.
The associated upper bound on the number
of true nulls in $R$ is
\[
t_\alpha(R)
=
\max_{\substack{I\subseteq R\\
\widetilde\phi_I^{\mathrm{cl}}=0}}|I|.
\]
Equivalently,
\[
t_\alpha(R)
=
\max_{\substack{S\subseteq\mathcal M\\
\widetilde\phi_S=0}}|S\cap R|.
\]
Indeed, a nonrejected $I$ under closure
has a locally nonrejected superset $S$,
so $|I|\le|S\cap R|$.
Conversely, for any locally nonrejected $S$,
the set $I=S\cap R$ is nonrejected under
closure, with the empty case covered
by convention.
It follows that
\[
R\text{ is compatible at order }k
\quad\Longleftrightarrow\quad
t_\alpha(R)\le k-1.
\]

Thus, compatibility expresses a closed-testing
bound as explicit constraints on elementary
rejection sets.
The procedures developed below select sets
satisfying these constraints and exploit
graphical structure to check them efficiently.
Compatibility is sufficient for strong
$k$-FWER control, but need not hold for
other valid constructions, such as augmentation.

\subsection{From Compatibility to a Rejection Procedure}

Compatibility identifies permissible
rejection sets, but a complete procedure
must specify which set to return.
Every set of size at most $k-1$ is
automatically compatible.
For $k=1$, the unique largest compatible
set is $R_{\mathrm{closed}}$.
For $k>1$, several inclusion-maximal
compatible sets may exist, and their
union need not be compatible.

\begin{example}[Compatible sets need not have a compatible union]
\label{ex:incompatible-union}
Let $m=3$, $k=2$, and suppose
\[
\phi_{\{1,2\}}
=
\phi_{\{1,3\}}
=
\phi_{\{1,2,3\}}
=1,
\qquad
\phi_{\{2,3\}}=0.
\]
The only compatibility constraint is
\[
|R\cap\{2,3\}|\le1.
\]
Both $R_1=\{1,2\}$ and $R_2=\{1,3\}$
satisfy this constraint, but their union
contains both indices 2 and 3 and
therefore violates it.

Starting from the empty set, examine
indices in order $1,2,3$ and accept
each addition only when compatibility
is preserved.
Indices 1 and 2 are added, but index 3
is skipped because adding it would
violate the constraint from $\{2,3\}$.
The output is $\{1,2\}$.
With order $1,3,2$, the output is
instead $\{1,3\}$.
Thus, the ordering resolves competing
compatible choices.
\end{example}

The next section defines sequential-addition
and ordered-prefix procedures that preserve
compatibility.
The local tests, ordering rule, and chosen
procedure together determine a unique
rejection set for each dataset.
The ordering may reflect scientific
priorities or observed evidence.
For the graphical methods developed later,
the graph supplies the local testing
weights, while the chosen procedure
ensures compatibility of the elementary
rejections.

\section{Constructing a Procedure from Given Local Tests}
\label{sec:constructing-procedure}

The compatibility principle identifies permissible
elementary rejection sets.
We now specify two ways to select such a set:
sequential addition, which skips a prohibited
addition and continues, and ordered-prefix
selection, which stops at the first prohibited
addition.

Throughout, the local tests $\phi_S$,
$S\subseteq\mathcal M$ with $|S|\ge k$,
are prespecified measurable functions of
the data.
Specify a measurable ordering
\[
i_1,\ldots,i_m
\]
of the elementary hypotheses.
It may reflect scientific priorities or
observed evidence, such as $p$-values,
weighted $p$-values, or test statistics.

\subsection{Sequential Addition}
\label{subsec:sequential-addition}

Initialize $R^{(0)}=\varnothing$.
At step $j$, form the proposed rejection set
\[
R_j^+=R^{(j-1)}\cup\{i_j\}.
\]
Accept the addition exactly when this set
is compatible:
\begin{equation}
\label{eq:sequential-construction}
R^{(j)}
=
\begin{cases}
R_j^+,
&\text{if }\phi_S=1
 \text{ for every }S\subseteq\mathcal M
 \text{ with }|S\cap R_j^+|\ge k,\\
R^{(j-1)},
&\text{otherwise}.
\end{cases}
\end{equation}
After examining all $m$ indices, return
$R_{\mathrm{seq}}=R^{(m)}$ and reject
precisely the hypotheses indexed by this set.

Here, $S$ ranges over subsets of $\mathcal M$
containing at least $k$ indices from the
proposed rejection set $R\cup\{i\}$.
If any corresponding intersection hypothesis
$H_S$ is not locally rejected, candidate
$i$ is skipped.
The procedure continues to the next
hypothesis, which may still be added.
The local tests and specified ordering
determine a unique rejection set for
each dataset.

\paragraph{Incremental checking.}
The current rejection set is already
compatible, so only constraints newly
activated by the candidate require checking.

\begin{proposition}[Incremental compatibility check]
\label{prop:incremental}
Suppose $R$ is compatible and $i\notin R$.
Then $R\cup\{i\}$ is compatible if and only if
\begin{equation}
\label{eq:incremental-check}
\phi_S=1
\quad
\text{for every }S\subseteq\mathcal M
\text{ satisfying }
i\in S,\qquad |S\cap R|=k-1.
\end{equation}
\end{proposition}

Thus, a candidate is blocked precisely
when a nonrejected intersection contains
it together with $k-1$ current rejections.
For example, when $k=2$, $m=3$, and
$R=\{1\}$, adding index 2 requires
\[
\phi_{\{1,2\}}=\phi_{\{1,2,3\}}=1.
\]
If that addition fails, index 3 may
nevertheless be accepted when
$\phi_{\{1,3\}}=\phi_{\{1,2,3\}}=1$.

\begin{corollary}[Strong control of sequential addition]
\label{cor:sequential}
Suppose every local intersection test
has level $\alpha$.
Then \eqref{eq:sequential-construction}
strongly controls the $k$-FWER at level
$\alpha$, including for a data-dependent
measurable ordering.
\end{corollary}

The ordering affects which compatible set
is selected, but not this validity argument.
The local tests must still satisfy their
level requirements.
In particular, allowing a data-dependent
ordering does not by itself justify
selecting local testing weights from
the observed $p$-values; that requires
a separate local validity argument.

\subsection{Properties and Illustration}
\label{subsec:sequential-properties}

Sequential addition selects an
inclusion-maximal compatible set.
For $k>1$, different orderings can
produce different outputs, including
sets of different sizes.

\begin{example}[Different orderings and compatible outputs]
\label{ex:sequential-ordering}
Let $m=4$ and $k=2$.
Suppose the only nonrejected intersections
of size at least two are $\{1,2\}$ and
$\{2,3\}$.
Compatibility is then equivalent to
\[
|R\cap\{1,2\}|\le1,
\qquad
|R\cap\{2,3\}|\le1.
\]
Thus, index 2 cannot be selected together
with index 1 or index 3, while index 4
is unrestricted.

With ordering $1,2,3,4$, sequential addition
proceeds as follows:
\begin{center}
\begin{tabular}{cll}
\toprule
Candidate & Decision and reason & Updated set\\
\midrule
1 & Accept: a singleton is compatible
  & $\{1\}$\\
2 & Skip: blocked by $\{1,2\}$
  & $\{1\}$\\
3 & Accept: both constraints remain satisfied
  & $\{1,3\}$\\
4 & Accept: neither constrained count changes
  & $\{1,3,4\}$\\
\bottomrule
\end{tabular}
\end{center}

With ordering $2,1,3,4$, index 2 is accepted
first, blocking indices 1 and 3 through
$\{1,2\}$ and $\{2,3\}$, respectively.
Index 4 is then accepted, giving $\{2,4\}$.

Both outputs are compatible, but their
cardinalities differ.
The ordering therefore determines which
permissible set is selected.
This example describes an observed local
decision pattern; error control additionally
requires valid local tests.
\end{example}

\begin{proposition}[Inclusion-maximality]
\label{prop:sequential-maximality}
The sequential output $R_{\mathrm{seq}}$
is inclusion-maximal among compatible
rejection sets: it is compatible, and
no strict superset is compatible.
\end{proposition}

A skipped index cannot become admissible
after further additions, so a single pass
suffices.
Inclusion-maximality does not imply maximum
cardinality, as
Example~\ref{ex:sequential-ordering} shows.

\paragraph{Recovery of conventional closure.}
At $k=1$, the dependence on ordering
disappears.

\begin{proposition}[Recovery of ordinary closure]
\label{prop:recovery-closure}
For $k=1$, if every hypothesis is considered
without additional eligibility restrictions,
sequential addition returns
\[
R_{\mathrm{seq}}=R_{\mathrm{closed}},
\]
regardless of the specified ordering.
\end{proposition}

Thus, ordinary closure determines a unique
largest compatible set, whereas for $k>1$
the ordering resolves potentially competing
inclusion-maximal choices.

\paragraph{Optional evidence requirements.}
Without an eligibility restriction,
the first $k-1$ hypotheses are rejected
automatically because every set of size
less than $k$ is compatible.
An eligibility requirement is particularly
useful with a fixed scientific ordering,
since compatibility alone does not require
individual evidence for these initial
rejections.

Prespecify a measurable eligibility rule,
such as $P_i\le\tau$ for a fixed
$\tau\in[0,1]$, and let $E$ be the
resulting eligible set.
Apply sequential addition only to indices
in $E$, retaining their relative order.
The set $E$ may depend on the data but
remains fixed throughout the procedure.
Compatibility is still checked against
all original intersections indexed by
subsets of $\mathcal M$; ineligible
hypotheses are excluded from selection,
not from the local checks.

Every accepted addition preserves
compatibility, so valid local tests
continue to yield strong $k$-FWER control.
The output is inclusion-maximal among
compatible subsets of $E$.
The first $\min\{k-1,|E|\}$ eligible
hypotheses are accepted without a
compatibility check, with their individual
evidence supplied by the eligibility rule.
Recovery and rejection-set comparisons
must account for any eligibility
restrictions imposed.

\subsection{Ordered-Prefix Selection}
\label{subsec:ordered-prefix}

A second construction requires the rejection
set to be an initial segment of the specified
ordering.
Define
\[
A_r=\{i_1,\ldots,i_r\},
\qquad A_0=\varnothing,
\]
and choose
\begin{equation}
\label{eq:prefix-rule}
r^\star
=
\max\left\{
r\in\{0,\ldots,m\}:
|S\cap A_r|\le k-1
\text{ for every }S\subseteq\mathcal M
\text{ with }|S|\ge k,\ \phi_S=0
\right\}.
\end{equation}
Return $R_{\mathrm{prefix}}=A_{r^\star}$.

The empty prefix is compatible, so the
maximum is well defined.
Moreover, any subset of a compatible set
is compatible.
Because the prefixes are nested, once a
prefix violates a constraint, every larger
prefix violates it as well.
The procedure therefore stops at the
first prohibited addition.

\begin{corollary}[Strong control of ordered-prefix selection]
\label{cor:prefix-control}
With level-$\alpha$ local intersection
tests, \eqref{eq:prefix-rule} strongly
controls the $k$-FWER at level $\alpha$
for any specified measurable ordering.
\end{corollary}

Prefix selection stops at a prohibited
candidate, whereas sequential addition
skips that candidate and continues.
For the same ordering and local tests,
without additional eligibility restrictions,
\[
R_{\mathrm{prefix}}
\subseteq R_{\mathrm{seq}}.
\]
Indeed, the procedures agree through
the largest compatible prefix, and
sequential addition never removes
accepted indices.

The prefix output need not be
inclusion-maximal.
In Example~\ref{ex:sequential-ordering},
with order $1,2,3,4$, it returns $\{1\}$,
whereas sequential addition returns
$\{1,3,4\}$.
Nevertheless, prefix selection is useful
when scientific priorities require an
initial segment or when compatibility
reduces to explicit stepdown comparisons.

These constructions supply the elementary
decision rules for the graphical methods
developed below.
The graph determines the local weights;
the chosen construction converts the
resulting local decisions into compatible
elementary rejections.

Sections~\ref{sec:k-closure}
and~\ref{sec:constructing-procedure}
provide the general inferential foundation.
We next specify local tests and graphical
weights that turn these constructions into
structured $k$-FWER-controlling procedures.

\section{Graphical Procedures for
\texorpdfstring{$k$}{k}-FWER Control}
\label{sec:graphical}

We combine graphical weighting with
compatibility-based sequential addition
to construct structured multiple testing
procedures.
The graph specifies how significance
weight is allocated across intersection
tests.
The algorithm uses these tests to determine
which elementary hypotheses can be rejected
while preserving compatibility.

The resulting procedure retains the familiar
graphical specification of initial weights
and directed transfers.
Its elementary decisions are determined
by the sequential-addition algorithm below.

\subsection{Graphical Weights and Local Tests}
\label{subsec:graphical-specification}

Prespecify initial node weights
\[
w_i(\mathcal M)\ge0,
\qquad
\sum_{i\in\mathcal M}w_i(\mathcal M)\le1,
\]
and a transition matrix $G=(g_{ij})$
satisfying
\[
g_{ii}=0,\qquad
g_{ij}\ge0,\qquad
\sum_{j\in\mathcal M}g_{ij}\le1.
\]
Node $i$ represents $H_i$.
An edge $i\to j$ with coefficient $g_{ij}$
specifies the fraction of node $i$'s
weight transferred to node $j$ when
$i$ is eliminated.
Any unallocated fraction is discarded.
The initial weights and transition
coefficients are fixed before observing
the data.

For a nonempty subset
$S\subseteq\mathcal M$, calculate its
weights by eliminating the nodes outside
$S$ using the standard graphical updates
\citep{bretz2009graphical}.
Write $w_i(S)$ and $g_{ij}(S)$ for
the resulting node weights and transition
coefficients.

When eliminating $j$ from a current
retained set $S$, update each remaining
node $l$ by
\begin{equation}
\label{eq:graph-weight-update}
w_l(S\setminus\{j\})
=
w_l(S)+w_j(S)g_{jl}(S).
\end{equation}
For distinct remaining nodes $l,r$, set
\begin{equation}
\label{eq:graph-transition-update}
g_{lr}(S\setminus\{j\})
=
\begin{cases}
\dfrac{g_{lr}(S)+g_{lj}(S)g_{jr}(S)}
      {1-g_{lj}(S)g_{jl}(S)},
& g_{lj}(S)g_{jl}(S)<1,\\[6pt]
0,&\text{otherwise},
\end{cases}
\end{equation}
and set the updated diagonal entries
to zero.
All quantities on the right-hand sides
are evaluated before eliminating $j$.

Under the standard graphical conventions,
the subset weights are independent of
elimination order and satisfy
\begin{equation}
\label{eq:graphical-weight-properties}
w_i(S)\ge0,\qquad
\sum_{i\in S}w_i(S)\le1,\qquad
w_i(S)\le w_i(B)
\quad(i\in B\subseteq S).
\end{equation}
Thus, eliminating other nodes cannot
reduce the weight of a retained node.

For each $S$ with $|S|\ge k$, define
\[
J(S)
=
\left\{
i\in S:
w_i(S)>0,\quad
P_i\le k\alpha w_i(S)
\right\},
\qquad
c(S)=|J(S)|.
\]
Use the local intersection test
\begin{equation}
\label{eq:graphical-local-test}
\phi_S=\mathbf{1}\{c(S)\ge k\}.
\end{equation}
The test therefore rejects when at
least $k$ positive-weight nodes cross
their respective thresholds.

\begin{proposition}[Local validity]
\label{prop:graphical-local-validity}
Under marginal validity of the component
$p$-values, \eqref{eq:graphical-local-test}
is a level-$\alpha$ test of $H_S$
under arbitrary dependence.
\end{proposition}

\subsection{The Graphical Sequential-Addition Procedure}
\label{subsec:graphical-algorithm}

Specify a measurable testing order
$i_1,\ldots,i_m$, reflecting scientific
priorities or observed evidence.
Starting from $R=\varnothing$, examine
each hypothesis in this order and add
its index exactly when compatibility
is preserved.

By Proposition~\ref{prop:incremental},
a candidate $i\notin R$ can be added
if and only if
\begin{equation}
\label{eq:graphical-compatibility}
c(S)\ge k
\quad
\text{for every }S\subseteq\mathcal M
\text{ with }
i\in S,\qquad |S\cap R|=k-1.
\end{equation}
These are the newly activated constraints:
adding $i$ raises the number of selected
indices in each such intersection
from $k-1$ to $k$.
Write
\[
\mathcal C(i,R)
=
\left\{
S\subseteq\mathcal M:
i\in S,\quad |S\cap R|=k-1
\right\}.
\]

\begin{algorithm}[!htbp]
\caption{Graphical sequential addition for $k$-FWER control}
\label{alg:graphical-sequential-addition}

\KwIn{%
$p$-values $P_1,\ldots,P_m$;
initial graphical weights and transition matrix;
testing order $i_1,\ldots,i_m$;
$\alpha\in(0,1)$ and $1\le k\le m$.
}
\KwOut{Elementary rejection set $R$.}

$R\gets\varnothing$\;

\For{$j=1,\ldots,m$}{
    $i\gets i_j$\;
    $\mathrm{accept}\gets\mathrm{true}$\;
    $\mathcal C\gets\mathcal C(i,R)$\;

    \While{$\mathrm{accept}=\mathrm{true}$
           and $\mathcal C\ne\varnothing$}{
        Select $S\in\mathcal C$ and set
        $\mathcal C\gets\mathcal C\setminus\{S\}$\;

        Obtain $w_l(S)$, $l\in S$, by reducing
        the initial graph to $S$, or retrieve
        a stored calculation\;

        Calculate
        $c(S)=
        \#\{l\in S:
        w_l(S)>0,\;
        P_l\le k\alpha w_l(S)\}$\;

        \If{$c(S)<k$}{
            $\mathrm{accept}\gets\mathrm{false}$\;
        }
    }

    \If{$\mathrm{accept}=\mathrm{true}$}{
        $R\gets R\cup\{i\}$\;
    }
}

Reject exactly the hypotheses indexed by $R$\;
\end{algorithm}

If $|R|<k-1$, the collection
$\mathcal C(i,R)$ is empty, so the candidate
is added automatically.
Thus, Algorithm~\ref{alg:graphical-sequential-addition}
rejects the first $k-1$ hypotheses
without requiring individual evidence.
Subsequently, a failed local test blocks
the candidate; otherwise, it is added.
A blocked candidate is skipped, and
testing continues.

For example, when $k=2$ and $R=\{1\}$,
candidate 3 requires all intersections
containing $\{1,3\}$ to pass.
When $R=\{1,2\}$, only intersections
containing candidate 3 and exactly one
of indices 1 and 2 require checking;
those containing both current rejections
have already passed.

\begin{corollary}[Graphical $k$-FWER control]
\label{cor:graphical-control}
Under marginal validity of the component
$p$-values, Algorithm~\ref{alg:graphical-sequential-addition}
strongly controls the $k$-FWER at level
$\alpha$ under arbitrary dependence,
for any measurable testing order.
\end{corollary}

\paragraph{Optional eligibility restrictions.}
For applications requiring individual
evidence before rejection, use the
eligibility rule described in
Section~\ref{subsec:sequential-properties}.
For example, prespecify a threshold $\tau$
and examine only hypotheses satisfying
$P_i\le\tau$, retaining their relative order.
This is particularly useful with a fixed
scientific ordering, since the first
$k-1$ additions otherwise require no
individual evidence.

Eligibility restricts elementary selection,
not the intersection family:
$\mathcal C(i,R)$ still ranges over
subsets of the original $\mathcal M$,
and all weights are calculated from
the original graph.
The resulting procedure preserves
compatibility and strong $k$-FWER control.
Its rejection set may differ from that
of the unrestricted algorithm, so recovery
and rejection-set comparisons must use
aligned eligibility conventions.

\paragraph{Recovery and graphical interpretation.}
Without additional eligibility restrictions,
the algorithm at $k=1$ returns the ordinary
closed-testing rejection set for the
graph-generated weighted Bonferroni tests,
independently of ordering.
With a common convention excluding
zero-weight components from threshold
crossings, it agrees with the corresponding
conventional graphical procedure.

The graph specifies weights and transfer
rules for the local tests.
Eliminating a node in a working graph
does not reject its elementary hypothesis;
only an accepted addition changes $R$.
Accepted and skipped indices may therefore
both appear in intersections used to
assess later candidates.

\paragraph{Exact implementation.}
Direct evaluation may require many subsets,
but weight monotonicity permits exact pruning.
If $I\subseteq J(S)$ and $|I|=k$, then
for every $I\subseteq B\subseteq S$,
\[
0<w_l(S)\le w_l(B),
\qquad
P_l\le k\alpha w_l(S)\le k\alpha w_l(B),
\quad l\in I.
\]
Hence $c(B)\ge k$ throughout this collection.
Section~\ref{sec:exact-checks} uses this
property for recursive pruning, with
stored subset weights and local decisions
reused across candidates.

The general worst-case cost remains
exponential.
For directed forests, including fallback
chains, Section~\ref{sec:tree-dp} provides
an exact polynomial-time dynamic program.
These implementations preserve the
rejection set of the specified procedure
and its error guarantee.

\subsection{Worked Example: A Fallback Graph}
\label{subsec:graphical-fallback-illustration}

\begin{figure}[htbp]
\centering
\begin{tikzpicture}[
  hypothesis/.style={
    circle, draw, minimum size=10mm,
    inner sep=1pt
  },
  >=stealth
]
\node[hypothesis, label=below:{$v_1=0.5$}]
  (h1) at (0,0) {$H_1$};
\node[hypothesis, label=below:{$v_2=0.3$}]
  (h2) at (2.5,0) {$H_2$};
\node[hypothesis, label=below:{$v_3=0.1$}]
  (h3) at (5,0) {$H_3$};
\node[hypothesis, label=below:{$v_4=0.1$}]
  (h4) at (7.5,0) {$H_4$};

\draw[->] (h1) -- node[above] {$1$} (h2);
\draw[->] (h2) -- node[above] {$1$} (h3);
\draw[->] (h3) -- node[above] {$1$} (h4);
\end{tikzpicture}
\caption{Fallback chain with initial weights
shown below the nodes and unit transfer
coefficients on the edges.}
\label{fig:fallback-example}
\end{figure}
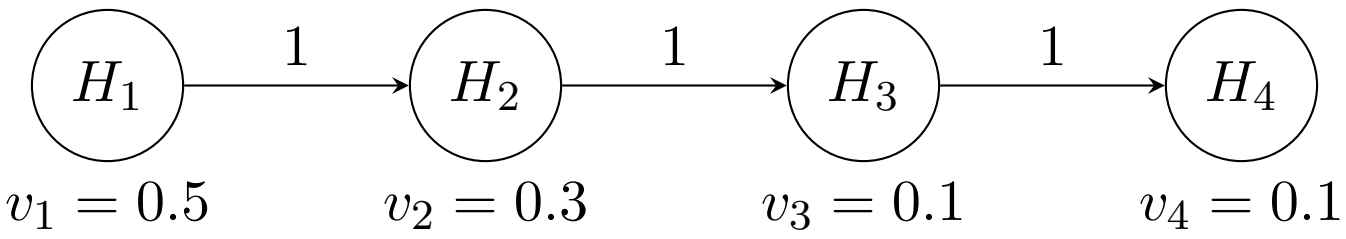

Consider the unit-transfer fallback graph
in Figure~\ref{fig:fallback-example}.
When a node is eliminated, its accumulated
weight passes to the next retained node
along the chain, or is discarded if
no such node remains.

Set
\[
k=2,\qquad \alpha=0.05,\qquad
(P_1,P_2,P_3,P_4)
=(0.010,0.012,0.004,0.020),
\]
and apply
Algorithm~\ref{alg:graphical-sequential-addition}
in the scientific priority order
$H_1,H_2,H_3,H_4$.

\paragraph{Subset weights and local decisions.}
For a retained set $S=\{s_1<\cdots<s_q\}$,
the fallback updates give
\begin{equation}
\label{eq:example-fallback-weights}
w_{s_\ell}(S)
=
\sum_{h=s_{\ell-1}+1}^{s_\ell}v_h,
\qquad
\ell=1,\ldots,q,\qquad s_0=0.
\end{equation}
For example, reducing the graph to $\{1,3\}$
transfers node 2's weight to node 3
and discards node 4's weight, yielding
\[
w_1(\{1,3\})=0.5,\qquad
w_3(\{1,3\})=0.4.
\]
The thresholds are therefore $(0.05,0.04)$,
and both components cross.

Table~\ref{tab:fallback-local-checks} summarizes
all local tests of size at least two.
Vectors follow increasing index order within $S$.
Since $k\alpha=0.1$, the thresholds are
$0.1w(S)$, and the local test rejects
exactly when $|J(S)|\ge2$.

\begin{table}[htbp]
\centering
\caption{Subset weights and crossing sets
for the fallback example.
Only $H_{\{3,4\}}$ is not locally rejected.}
\label{tab:fallback-local-checks}
\begin{tabular}{ccc}
\toprule
$S$ & Weights $w(S)$ & Crossing set $J(S)$\\
\midrule
$\{1,2\}$       & $(0.5,0.3)$         & $\{1,2\}$\\
$\{1,3\}$       & $(0.5,0.4)$         & $\{1,3\}$\\
$\{1,4\}$       & $(0.5,0.5)$         & $\{1,4\}$\\
$\{2,3\}$       & $(0.8,0.1)$         & $\{2,3\}$\\
$\{2,4\}$       & $(0.8,0.2)$         & $\{2,4\}$\\
$\{3,4\}$       & $(0.9,0.1)$         & $\{3\}$\\
$\{1,2,3\}$     & $(0.5,0.3,0.1)$     & $\{1,2,3\}$\\
$\{1,2,4\}$     & $(0.5,0.3,0.2)$     & $\{1,2,4\}$\\
$\{1,3,4\}$     & $(0.5,0.4,0.1)$     & $\{1,3\}$\\
$\{2,3,4\}$     & $(0.8,0.1,0.1)$     & $\{2,3\}$\\
$\{1,2,3,4\}$   & $(0.5,0.3,0.1,0.1)$ & $\{1,2,3\}$\\
\bottomrule
\end{tabular}
\end{table}

\paragraph{Sequential decisions.}
The algorithm proceeds as follows.
\begin{enumerate}
\item
\textbf{Consider $H_1$.}
A singleton is automatically compatible
when $k=2$, so $R=\{1\}$.

\item
\textbf{Consider $H_2$.}
The newly activated intersections are
\[
\mathcal C(2,\{1\})
=
\bigl\{
\{1,2\},\{1,2,3\},
\{1,2,4\},\{1,2,3,4\}
\bigr\}.
\]
Every local test rejects, so $R=\{1,2\}$.

\item
\textbf{Consider $H_3$.}
Only intersections containing candidate 3
and exactly one current rejection
require checking:
\[
\mathcal C(3,\{1,2\})
=
\bigl\{
\{1,3\},\{1,3,4\},
\{2,3\},\{2,3,4\}
\bigr\}.
\]
All four tests reject, giving $R=\{1,2,3\}$.
Intersections containing both indices
1 and 2 have already passed.

\item
\textbf{Consider $H_4$.}
The required checks are
\[
\mathcal C(4,\{1,2,3\})
=
\bigl\{
\{1,4\},\{2,4\},\{3,4\}
\bigr\}.
\]
The first two tests reject, but
$H_{\{3,4\}}$ does not:
its thresholds are $(0.09,0.01)$,
and only $P_3$ crosses.
Adding index 4 would therefore violate
compatibility, so it is skipped.
\end{enumerate}
The final rejection set is
\[
R=\{1,2,3\}.
\]

\paragraph{Interpretation.}
The only nonrejected intersection of size at least two is
$\{3,4\}$, so compatibility reduces to
\[
|R\cap\{3,4\}|\le1.
\]
The specified order selects $H_3$
before $H_4$; order $1,2,4,3$ would
instead return $\{1,2,4\}$.
Thus, the graph determines the local
constraints, while the order resolves
competing compatible choices.
Both ordering rules yield strong
$2$-FWER control under marginal validity.

The table lists all intersections for
illustration.
An implementation can stop at the first
failed check and use the propagation
rules developed next to avoid
redundant calculations.

\section{Exact Implementation of Compatibility Checks}
\label{sec:exact-checks}

Algorithm~\ref{alg:graphical-sequential-addition}
accepts a candidate when every newly activated
intersection passes its local test.
This section develops an exact implementation
that groups these requirements and uses
local propagation to avoid unnecessary tests.

The development has three steps:
decompose each candidate check into collections
of intersections, evaluate those collections
recursively, and insert the resulting calculation
into the graphical sequential-addition algorithm.
The elementary rejection rule remains unchanged.

\subsection{Decomposing a Candidate Check}

Let $R$ be the current compatible rejection set,
let $i\notin R$ be the candidate, and write
\[
A=\mathcal M\setminus R.
\]
If $|R|<k-1$, adding $i$ is automatically
compatible.
Otherwise, Proposition~\ref{prop:incremental}
requires checking exactly the intersections
$B$ satisfying
\[
i\in B,\qquad |B\cap R|=k-1.
\]

Group these intersections according to
which current rejections they contain.
For each $U\subseteq R$ with $|U|=k-1$,
define
\[
I_U=U\cup\{i\},
\qquad
S_U=A\cup U.
\]
The set $I_U$ contains the candidate and
the selected $k-1$ current rejections.
The set $S_U$ is the largest intersection
containing these indices but no other
current rejections.
Consequently,
\[
\{B\subseteq\mathcal M:
i\in B,\ B\cap R=U\}
=
\{B:I_U\subseteq B\subseteq S_U\}.
\]

For $I\subseteq S$ with $|I|=k$, define
\begin{equation}
\label{eq:certificate}
C_S(I)
=
\prod_{B:\,I\subseteq B\subseteq S}\phi_B.
\end{equation}
Thus, $C_S(I)=1$ exactly when every
intersection between $I$ and $S$
is locally rejected.
We call this a certificate for that
collection of requirements.

\begin{proposition}[Exact candidate acceptance criterion]
\label{prop:retained}
Let $R$ be a compatible rejection set,
let $i\in\mathcal M\setminus R$, and
suppose $|R|\ge k-1$.
For each $U\subseteq R$ with $|U|=k-1$,
define
\[
I_U=U\cup\{i\},
\qquad
S_U=(\mathcal M\setminus R)\cup U.
\]
Then $R\cup\{i\}$ is compatible if and
only if
\begin{equation}
\label{eq:accept-certificates}
C_{S_U}(I_U)=1
\qquad
\text{for every }U\subseteq R
\text{ with }|U|=k-1.
\end{equation}
\end{proposition}

Every certificate must succeed.
A failed certificate identifies a
nonrejected intersection that would
contain $k$ elementary rejections
after the proposed addition.

\subsection{Local Propagation and Recursive Evaluation}
\label{subsec:recursive-certification}

The certificate in \eqref{eq:certificate}
is defined through many local tests.
Monotone graphical weights allow some
of these tests to be resolved together.

\paragraph{Local $k$-consonance.}
For $k=1$, local consonance means that
whenever $\phi_S=1$, there exists an
index $i\in S$ such that
\[
\phi_B=1
\qquad
\text{for every }B\text{ with }
i\in B\subseteq S.
\]
Thus, $H_i$ is rejected by closed testing
within the subfamily indexed by $S$.
The following definition replaces that
component by a set of $k$ components.

\begin{definition}[Local $k$-consonance]
\label{def:local-k-consonance}
A family of local tests is
\emph{locally $k$-consonant} if, whenever
$\phi_S=1$ with $|S|\ge k$, there exists
$I\subseteq S$, $|I|=k$, such that
\[
\phi_B=1
\qquad
\text{for every }I\subseteq B\subseteq S.
\]
The set $I$ is called a witness block
for $S$.
\end{definition}

Recall the graphical crossing set
\[
J(S)
=
\left\{
l\in S:
w_l(S)>0,\quad
P_l\le k\alpha w_l(S)
\right\},
\qquad
\phi_S=\mathbf{1}\{|J(S)|\ge k\}.
\]
The graph-generated weights satisfy
\begin{equation}
\label{eq:monotone}
w_l(S)\le w_l(B),
\qquad
l\in B\subseteq S,\quad |B|\ge k.
\end{equation}

\begin{proposition}[Local propagation]
\label{prop:propagation}
Suppose the subset weights satisfy
\eqref{eq:monotone}.
If $\phi_S=1$, choose any
$I\subseteq J(S)$ with $|I|=k$.
Then
\[
\phi_B=1
\qquad
\text{for every }B\text{ satisfying }
I\subseteq B\subseteq S.
\]
Thus, every such $I$ is a witness block
for $S$, and the graphical local tests
are locally $k$-consonant.
\end{proposition}

\paragraph{Pruning a certificate calculation.}
Fix $I\subseteq S$ with $|I|=k$.
The nodes in $I$ are protected:
every intersection considered in
$C_S(I)$ must retain them.
Other nodes may be eliminated.

Proposition~\ref{prop:propagation} gives
the successful pruning rule
\begin{equation}
\label{eq:certificate-success}
I\subseteq J(S)
\quad\Longrightarrow\quad
C_S(I)=1.
\end{equation}
Once all protected nodes cross, every
further reduction retaining those nodes
passes.
Conversely, $\phi_S=0$ immediately implies
$C_S(I)=0$.
If neither conclusion applies, the
smaller intersections remain unresolved
and are examined recursively.

Local rejection alone is insufficient
for successful pruning.
The crossings in $S$ may involve
unprotected nodes that disappear in
a smaller intersection.
The condition $I\subseteq J(S)$ ensures
that the protected nodes themselves
support every required rejection.

\begin{algorithm}[!htbp]
\caption{Recursive evaluation of a compatibility certificate}
\label{alg:recursive-certificate}

\KwIn{%
Sets $I\subseteq S\subseteq\mathcal M$
with $|I|=k$; the prespecified graph;
$p$-values, $\alpha$, and $k$.
}
\KwOut{The certificate $C_S(I)$.}

\If{$C_S(I)$ has been stored}{
    \Return{the stored value}\;
}

Obtain the reduced weights $w_l(S)$,
$l\in S$, or retrieve a stored calculation\;

Calculate $J(S)$ and
$\phi_S=\mathbf{1}\{|J(S)|\ge k\}$\;

\If{$\phi_S=0$}{
    Store $C_S(I)=0$\;
    \Return{$0$}\;
}

\If{$I\subseteq J(S)$}{
    Store $C_S(I)=1$\;
    \Return{$1$}\;
}

\ForEach{$j\in S\setminus I$}{
    Evaluate $C_{S\setminus\{j\}}(I)$
    recursively\;

    \If{$C_{S\setminus\{j\}}(I)=0$}{
        Store $C_S(I)=0$\;
        \Return{$0$}\;
    }
}

Store $C_S(I)=1$\;
\Return{$1$}\;
\end{algorithm}

\begin{proposition}[Exactness of recursive evaluation]
\label{prop:recursive-certification}
Under the weight monotonicity condition
\eqref{eq:monotone}, Algorithm~\ref{alg:recursive-certificate}
returns
\[
C_S(I)
=
\prod_{B:\,I\subseteq B\subseteq S}\phi_B
\]
for every $I\subseteq S$ with $|I|=k$.
\end{proposition}

\paragraph{Updating the graphical algorithm.}
In Algorithm~\ref{alg:graphical-sequential-addition},
replace the loop over individual intersections
in $\mathcal C(i,R)$ by:
\begin{enumerate}
\item
If $|R|<k-1$, accept the candidate.

\item
Otherwise, for each $U\subseteq R$
with $|U|=k-1$, form
\[
I_U=U\cup\{i\},
\qquad
S_U=(\mathcal M\setminus R)\cup U,
\]
and evaluate $C_{S_U}(I_U)$ using
Algorithm~\ref{alg:recursive-certificate}.

\item
Skip the candidate as soon as a
certificate returns zero.
Accept the addition if every certificate
returns one.
\end{enumerate}
The testing order and continuation
after a blocked candidate are unchanged.
Witness blocks simplify these checks;
they do not independently authorize
elementary rejections.

\begin{corollary}[Equivalence of implementations]
\label{cor:recursive-equivalence}
The certificate implementation returns
the same rejection set as
Algorithm~\ref{alg:graphical-sequential-addition}
for every dataset and specified testing
order.
Under marginal validity, it therefore
strongly controls the $k$-FWER at
level $\alpha$.
\end{corollary}

\subsection{Illustration and Computational Scope}

Consider the fallback example in
Section~\ref{subsec:graphical-fallback-illustration}.
When $R=\{1\}$ and candidate $i=2$,
the only choice is $U=\{1\}$.
The required certificate is
\[
C_{\mathcal M}(\{1,2\})
=
\phi_{\{1,2\}}
\phi_{\{1,2,3\}}
\phi_{\{1,2,4\}}
\phi_{\mathcal M}.
\]
The full graph has
\[
J(\mathcal M)=\{1,2,3\}.
\]
Both protected nodes cross, so
$C_{\mathcal M}(\{1,2\})=1$
after one local calculation.
The three smaller intersection tests
need not be evaluated separately.

For candidate 3, the current rejection
set is $R=\{1,2\}$.
The two certificates are
\[
C_{\{1,3,4\}}(\{1,3\}),
\qquad
C_{\{2,3,4\}}(\{2,3\}).
\]
Their working crossing sets are
$\{1,3\}$ and $\{2,3\}$, respectively.
Both certificates succeed immediately,
resolving four intersection requirements
through two local calculations.

For candidate 4, the current rejection
set is $R=\{1,2,3\}$.
The certificates reduce to the pair
tests on $\{1,4\}$, $\{2,4\}$, and
$\{3,4\}$.
The last fails:
\[
C_{\{3,4\}}(\{3,4\})
=
\phi_{\{3,4\}}=0.
\]
The algorithm therefore returns
$R=\{1,2,3\}$, as in the direct
implementation.

In this example, every certificate is resolved
at its initial working set.
For another dataset, suppose
$\phi_{\{1,2,3,4\}}=1$, but the protected
set $I=\{1,2\}$ is not contained in
$J(\{1,2,3,4\})$.
Neither stopping rule applies, so
Algorithm~\ref{alg:recursive-certificate}
recursively evaluates
\[
C_{\{1,2,3\}}(\{1,2\}),
\qquad
C_{\{1,2,4\}}(\{1,2\}),
\]
stopping as soon as either returns zero.
If both recursive branches reach the shared
pair certificate $C_{\{1,2\}}(\{1,2\})$,
its stored value is reused.

\paragraph{Graphical implementation.}
Each child calculation eliminates one
unprotected node from its working graph.
Standard graphical updates provide the
child weights while retaining the
protected nodes.
Order-independent subset weights allow
reduced graphs and local decisions
to be stored by $S$ and reused across
branches and candidates.
Certificates are stored by $(I,S)$.

\paragraph{Computational scope.}
For a candidate with $|R|\ge k-1$,
there are
\[
\binom{|R|}{k-1}
\]
certificate groups.
A certificate $C_S(I)$ can involve
up to $2^{|S\setminus I|}$ working
subsets.
Pruning and stored calculations reduce
redundancy, but the general worst-case
cost remains exponential.

The next section exploits directed
forest structure to obtain polynomial-time
compatibility checks.
For these graphs, a retained node's
weight is determined by its nearest
retained ancestor.
Fallback chains are the special case
in which that ancestor is the preceding
retained node.
This additional structure permits
dynamic programming in place of
explicit subset search.

\section{Exact Dynamic Programming for
Tree-Structured Graphical Procedures}
\label{sec:tree-dp}

Tree-based graphs naturally represent testing
priorities in clinical trials, for example,
when a primary endpoint leads to several
secondary endpoints.
We consider directed forests, whose edges
point from parents to children and whose
nodes have at most one parent.
For these graphs, a retained node's weight
depends only on its nearest retained ancestor.
This property yields an exact polynomial-time
implementation of compatibility checks.
Unit-transfer fallback chains are a special case.

\subsection{Forest Structure and Subset Weights}

Let the initial graph be a directed forest
with nonnegative weights and transfer
coefficients satisfying
\[
v_j\ge0,\qquad
\sum_{j\in\mathcal M}v_j\le1,
\qquad
g_{jc}\ge0,\qquad
\sum_{c\in\operatorname{ch}(j)}g_{jc}\le1,
\]
where $\operatorname{ch}(j)$ denotes the
children of node $j$.
All other transition coefficients are zero.
Eliminating a node transfers its accumulated
weight to its children according to these
coefficients; any unallocated weight is discarded.
A node with zero initial weight may acquire
positive weight through transfers from
eliminated ancestors.

Write $\operatorname{an}(j)$ for the strict
ancestors of $j$.
For $a\in\operatorname{an}(j)\cup\{0\}$,
let $\omega_j(a)$ be the weight at retained
node $j$ when its nearest retained ancestor
is $a$.
The auxiliary state $a=0$ means that no
strict ancestor is retained.

If $a\ne0$, write the path from $a$ to $j$ as
\[
a=t_0\longrightarrow t_1
\longrightarrow\cdots\longrightarrow t_r=j.
\]
Then
\begin{equation}
\label{eq:tree-ancestor-weight}
\omega_j(a)
=
\sum_{\ell=1}^{r}
v_{t_\ell}
\prod_{u=\ell}^{r-1}g_{t_u,t_{u+1}},
\end{equation}
with empty products equal to one.
The weight of $a$ is excluded because
a retained node does not release its weight.
For $a=0$, use the same formula with
$t_1,\ldots,t_r=j$ denoting the path
from the component root to $j$.

\begin{lemma}[Nearest-retained-ancestor representation]
\label{lem:tree-ancestor-weight}
For a retained set $S$ and $j\in S$,
let $a_S(j)$ be the nearest strict ancestor
of $j$ in $S$, or $0$ if none exists.
Standard graphical elimination gives
\[
w_j(S)=\omega_j(a_S(j)).
\]
\end{lemma}

For each admissible ancestor state, define
\begin{equation}
\label{eq:tree-crossing-indicator}
d_j(a)
=
\mathbf{1}\left\{
\omega_j(a)>0,\quad
P_j\le k\alpha\omega_j(a)
\right\}.
\end{equation}
The positive-weight condition excludes
nodes with $\omega_j(a)=0$ from the
crossing count, even if $P_j=0$,
consistently with the graphical local tests.
For any retained set $S$,
\[
c(S)=\sum_{j\in S}d_j(a_S(j)),
\]
and its local test rejects exactly when
$c(S)\ge k$.
The representation and the dynamic program
below remain valid when initial or
accumulated weights are zero.

For a unit-transfer fallback chain
$H_1\longrightarrow\cdots\longrightarrow H_m$,
\[
\omega_j(a)=\sum_{h=a+1}^{j}v_h,
\qquad a=0,\ldots,j-1.
\]
Thus, the nearest retained ancestor is
the preceding retained node, recovering
the subset weights in
\eqref{eq:example-fallback-weights}.

\subsection{Dynamic Program and Exact Compatibility Criterion}

Fix a proposed rejection set
$C\subseteq\mathcal M$.
A blocking intersection is a retained set
$S$ satisfying
\[
|S\cap C|\ge k,\qquad c(S)<k.
\]
The dynamic program searches for such a set
by maximizing the number of proposed
rejections at each crossing count.

Let $\mathcal T_j$ be the subtree rooted at $j$.
For $S\subseteq\mathcal T_j$ and external
ancestor state
$a\in\operatorname{an}(j)\cup\{0\}$,
each retained node uses its nearest retained
ancestor in $S$, or $a$ if none exists.
Let $c_j^a(S)$ be the resulting crossing count.
Define
\begin{equation}
\label{eq:tree-dp-state}
F_j^a(b)
=
\max_{\substack{S\subseteq\mathcal T_j\\
                 c_j^a(S)=b}}
|S\cap C|,
\qquad b=0,\ldots,k-1.
\end{equation}
An unattainable state has value $-\infty$.
The empty retained set contributes zero
crossings and zero proposed rejections.
Counts of $k$ or more crossings are omitted
because they cannot contribute to a
blocking intersection.

\paragraph{Subtree recursion.}
For vectors indexed by $b=0,\ldots,k-1$,
define the truncated max-convolution
\begin{equation}
\label{eq:tree-convolution}
(X\star Y)(b)
=
\max_{0\le t\le b}
\{X(t)+Y(b-t)\}.
\end{equation}
This operation combines crossing counts
and proposed-rejection counts from disjoint
subtrees.
It is associative and commutative, with
identity vector
\[
e(0)=0,\qquad
e(b)=-\infty,\quad b=1,\ldots,k-1.
\]
A combination over no subtrees equals $e$.

For each node $j$ and admissible state $a$,
set
\begin{equation}
\label{eq:tree-child-combinations}
A_j^a
=
\mathop{\star}_{c\in\operatorname{ch}(j)}F_c^a,
\qquad
B_j
=
\mathop{\star}_{c\in\operatorname{ch}(j)}F_c^j.
\end{equation}
If $j$ is eliminated, its child subtrees
inherit state $a$, giving $A_j^a$.
If $j$ is retained, they inherit state $j$,
giving $B_j$.

\begin{proposition}[Exact subtree recursion]
\label{prop:tree-dp-recursion}
For every admissible ancestor state $a$
and $b=0,\ldots,k-1$,
\begin{equation}
\label{eq:tree-dp-recursion}
F_j^a(b)
=
\max\left\{
A_j^a(b),\,
\mathbf{1}\{j\in C\}
+
B_j\bigl(b-d_j(a)\bigr)
\right\},
\end{equation}
where the second term is omitted if
$b<d_j(a)$.
\end{proposition}

Evaluate the recursion from leaves to roots.
At a leaf, $A_j^a=B_j=e$, so
\eqref{eq:tree-dp-recursion} also supplies
the initialization.
The two terms correspond to eliminating
or retaining $j$.
Conditional on this choice and the ancestor
state, choices in distinct child subtrees
do not affect one another's weights.
Their counts therefore combine through
\eqref{eq:tree-convolution}.

\paragraph{Combining components.}
Let $\mathcal Q$ be the set of forest roots
and define
\begin{equation}
\label{eq:tree-root-combination}
F=\mathop{\star}_{r\in\mathcal Q}F_r^0.
\end{equation}
Thus, $F(b)$ is the largest number of
proposed rejections in any retained set
with exactly $b$ crossings.

\begin{theorem}[Exact compatibility criterion]
\label{thm:tree-dp-compatibility}
The proposed rejection set $C$ is compatible
if and only if
\begin{equation}
\label{eq:tree-dp-compatibility}
F(b)\le k-1,
\qquad b=0,\ldots,k-1.
\end{equation}
\end{theorem}

Storing maximizing choices permits
reconstruction of a blocking intersection
whenever compatibility fails.

\subsection{Implementation and Computational Complexity}

\paragraph{Precomputation.}
The ancestor weights and crossing indicators
do not depend on $C$ and are calculated once.
Initialize $\omega_r(0)=v_r$ at each root.
Process nodes from roots to leaves,
using, for each child $c$ of $j$,
\begin{equation}
\label{eq:tree-weight-precomputation}
\begin{aligned}
\omega_c(j)&=v_c,\\
\omega_c(a)&=v_c+g_{jc}\omega_j(a),
\qquad a\in\operatorname{an}(j)\cup\{0\}.
\end{aligned}
\end{equation}
The first line applies when $j$ is retained;
the second applies when it is eliminated.
Calculate $d_j(a)$ from
\eqref{eq:tree-crossing-indicator}.

\paragraph{Sequential addition.}
Initialize $R=\varnothing$ and examine
candidates in the specified order.
For candidate $i$, form $C=R\cup\{i\}$.
If $|C|<k$, accept the addition.
Otherwise, evaluate
\eqref{eq:tree-dp-recursion} from leaves
to roots, combine the root tables using
\eqref{eq:tree-root-combination}, and
accept exactly when
\eqref{eq:tree-dp-compatibility} holds.
A failed check leaves $R$ unchanged,
and the procedure continues.
The dynamic-programming tables are
recomputed for each proposed set $C$;
the ancestor weights and crossing
indicators are reused.

\begin{corollary}[Exact implementation and error control]
\label{cor:tree-dp-control}
Under the directed-forest assumptions,
replacing the compatibility checks in
Algorithm~\ref{alg:graphical-sequential-addition}
by this dynamic program leaves the
rejection set unchanged for every dataset
and specified testing order.
Under marginal validity, the resulting
procedure strongly controls the $k$-FWER
at level $\alpha$ under arbitrary dependence.
\end{corollary}

\paragraph{Computational complexity.}
Count arithmetic operations and comparisons
at unit cost.
Write
\[
h_j=|\operatorname{an}(j)|,
\qquad
c_j=|\operatorname{ch}(j)|.
\]
There are
\[
N=\sum_{j\in\mathcal M}(h_j+1)\le m^2
\]
node--ancestor pairs.
Precomputation takes constant time per pair,
hence $O(m^2)$ time and storage.

Each dynamic-programming vector has $k$
entries, and a convolution costs $O(k^2)$.
Consequently, one compatibility check takes
\[
O\left(
k^2\sum_{j\in\mathcal M}(h_j+1)(c_j+1)
+k^2|\mathcal Q|
\right)
=
O(k^2m^2)
\]
operations.
To see the last equality, if $p(x)$ is
the parent of a nonroot node $x$, then
\[
\sum_{j\in\mathcal M}(h_j+1)c_j
=
\sum_{x:\,p(x)\text{ exists}}(h_{p(x)}+1)
=
\sum_{x:\,p(x)\text{ exists}}h_x
=
O(m^2).
\]
The tables require $O(km^2)$ storage.
With at most $m$ candidate checks and
reuse of the allocated table storage,
the overall bounds are
\[
\text{Time: }O(k^2m^3),
\qquad
\text{Storage: }O(km^2).
\]
These are worst-case bounds; shallower
forests can require fewer operations.

The method permits branching, unequal
transfer fractions, discarded weight,
and multiple components.
Graphs with multiple parents or directed
cycles are not covered by this result,
because a single ancestor state need not
summarize their incoming weight.

\section{Connections with Existing Multiple Testing Procedures}
\label{sec:existing-methods}

This section establishes relationships between
the compatibility framework and existing
multiple testing procedures.
We first compare its elementary decisions
with generalized closure and graphical
$k$-FWER procedures.
We then show how weighted generalized Holm
and an ordered stopping construction arise
from suitable local intersection tests.

\subsection{Relationship to Guo--Rao Generalized Closure}
\label{subsec:guorao-relationship}

The generalized closure construction of
\citet{guo2010stepwise} uses a $p$-value
rank condition to determine which intersections
must be locally rejected before rejecting
an elementary hypothesis.
Their theorem considers local tests defined
through ordered component $p$-values.
Here, we retain their elementary rejection
rule while allowing arbitrary valid local
intersection tests, and show that the
resulting rejection set is compatible.

\paragraph{The rank-based rejection rule.}
Given the same local intersection tests
$\phi_S$, define
\begin{equation}
\label{eq:guorao-rule}
R_{\mathrm{GR}}
=
\left\{
i\in\mathcal M:
\phi_S=1
\text{ for every }
S\subseteq\mathcal M
\text{ satisfying }
i\in S,\ |S|\ge k,\
P_{(k:S)}\le P_i
\right\},
\end{equation}
where $P_{(k:S)}$ is the $k$th smallest
$p$-value in $S$.

Thus, deciding $H_i$ requires checking
intersections containing at least $k$
component $p$-values no larger than $P_i$.
The rank condition selects the intersections
to be checked; it is not an additional
local testing criterion.

If no intersection qualifies, the
requirement holds vacuously and $H_i$
is rejected.
In particular, every hypothesis with
$P_i<P_{(k:\mathcal M)}$ is automatically
rejected.
Without ties, these are the first
$k-1$ hypotheses in increasing-$p$ order.

\begin{proposition}[Compatibility of Guo--Rao decisions]
\label{prop:guorao-compatible}
For every realization of the data,
$R_{\mathrm{GR}}$ is compatible with
the local decisions.
Consequently, valid level-$\alpha$
local intersection tests yield strong
$k$-FWER control.
\end{proposition}

The rank-based rule therefore selects
a particular compatible rejection set.
Sequential addition uses the same
compatibility constraint but resolves
elementary choices through its testing
order.

\begin{proposition}[Inclusion under increasing-$p$ ordering]
\label{prop:guorao-inclusion}
Let $R_{\mathrm{seq}}$ be the output of
sequential addition in nondecreasing
$p$-value order, using the same local
tests and no additional eligibility
restriction.
Then, for every dataset,
\[
R_{\mathrm{GR}}\subseteq R_{\mathrm{seq}}.
\]
\end{proposition}

This inclusion is a property of the
elementary decision rules.
It requires neither monotone weights
nor a particular local test statistic.
When the shared local tests are valid,
both procedures have strong $k$-FWER
control, and increasing-$p$ sequential
addition makes at least the same
rejections for every dataset.

\paragraph{Strict inclusion with graphical local tests.}
Let $m=3$, $k=2$, and $\alpha=0.05$.
Consider the unit-transfer fallback graph
\[
H_1\longrightarrow H_2\longrightarrow H_3
\]
with initial weights
\[
(v_1,v_2,v_3)=(0.05,0.05,0.90)
\]
and observed $p$-values
\[
(P_1,P_2,P_3)=(0.004,0.020,0.030).
\]
Use the graphical $2$-crossing local
tests from Section~\ref{sec:graphical}.
Their calculations are
\begin{center}
\begin{tabular}{ccccc}
\toprule
$S$ & Subset weights
& Thresholds $2\alpha w(S)$
& $J(S)$ & $\phi_S$\\
\midrule
$\{1,2\}$
& $(0.05,0.05)$
& $(0.005,0.005)$
& $\{1\}$ & 0\\
$\{1,3\}$
& $(0.05,0.95)$
& $(0.005,0.095)$
& $\{1,3\}$ & 1\\
$\{2,3\}$
& $(0.10,0.90)$
& $(0.010,0.090)$
& $\{3\}$ & 0\\
$\{1,2,3\}$
& $(0.05,0.05,0.90)$
& $(0.005,0.005,0.090)$
& $\{1,3\}$ & 1\\
\bottomrule
\end{tabular}
\end{center}
Vectors within each row follow increasing
hypothesis index.

For $\{1,2\}$, node 3's weight is
discarded because it has no surviving
recipient.
For $\{2,3\}$, node 2 receives node 1's
weight, but its threshold remains below
$P_2$.
Thus, the nonrejected intersections are
exactly $\{1,2\}$ and $\{2,3\}$.

Under the Guo--Rao rule, $H_1$ is
automatically rejected because
$P_1<P_{(2:\mathcal M)}$.
Hypothesis $H_2$ is blocked by $\{1,2\}$,
and $H_3$ is blocked by $\{2,3\}$.
Both intersections satisfy the relevant
rank condition.
Consequently,
\[
R_{\mathrm{GR}}=\{1\}.
\]

Sequential addition in order $1,2,3$
also accepts index 1 and skips index 2.
The current set remains $\{1\}$.
Adding index 3 requires only
\[
\phi_{\{1,3\}}=1,
\qquad
\phi_{\{1,2,3\}}=1.
\]
Both conditions hold, giving
\[
R_{\mathrm{seq}}=\{1,3\}
\supsetneq R_{\mathrm{GR}}.
\]
The nonrejected intersection $\{2,3\}$
does not block this addition because
index 2 was not accepted.
It contains only one final rejection.

The example identifies the source of
the difference.
The rank-based rule checks $\{2,3\}$
when deciding $H_3$ because $P_2<P_3$,
even though $H_2$ is retained.
Sequential compatibility instead counts
the elementary rejections actually accepted.

\paragraph{Role of ordering and local decisions.}
The inclusion in
Proposition~\ref{prop:guorao-inclusion}
depends on increasing-$p$ ordering.
For the same example, order $2,1,3$
first accepts index 2, then blocks
indices 1 and 3 through the nonrejected
pairs.
It returns
\[
R_{\mathrm{seq}}=\{2\},
\]
which does not contain
$R_{\mathrm{GR}}=\{1\}$.
Other orderings retain strong control,
but need not preserve the inclusion.

More generally, compatibility itself
uses only the binary local decisions
$\phi_S$ and the proposed rejection set.
Elementary $p$-values are not required
when valid intersection tests are available
directly and an ordering is supplied
through scientific priorities or other
statistics.

This preserves the test-based character
of conventional closure.
For $k>1$, however, a nonrejected
intersection restricts combinations of
elementary rejections without uniquely
determining which components may be
selected.
Sequential addition resolves these choices
through its ordering, while compatibility
supplies the common error-control guarantee.

\subsection{Relationship to Graphical Procedures
of \citet{robertson2020graphical}}

\citet{robertson2020graphical} develop
augmented and generalized graphical procedures
for $k$-FWER control.
Both use graph-generated weights, but their
elementary decision rules differ from
compatibility-based selection.

\paragraph{Augmented graphical testing.}
Augmentation applies an ordinary
FWER-controlling graphical procedure and
adds at most $k-1$ rejections.
Writing $V_{\mathrm{orig}}$ and
$V_{\mathrm{aug}}$ for the respective
numbers of false rejections gives
\[
V_{\mathrm{aug}}\le V_{\mathrm{orig}}+k-1,
\qquad
\{V_{\mathrm{aug}}\ge k\}
\subseteq
\{V_{\mathrm{orig}}\ge1\}.
\]
Thus, the original FWER guarantee implies
$k$-FWER control.
The additional rejections may follow the
graphical testing strategy, but need not
satisfy our compatibility constraints.
Compatibility-based selection instead
requires every intersection containing
at least $k$ selected indices to be
locally rejected.

\paragraph{Generalized graphical testing.}
The generalized procedure adapts the
stepdown construction of \citet{romanowolf2010}.
It initially rejects hypotheses satisfying
\[
P_i\le k\alpha w_i(\mathcal M).
\]
If fewer than $k$ hypotheses are rejected,
the main procedure stops; optional additions
may increase the total to at most $k-1$.
Otherwise, let $R$ be the cumulative
rejection set and $A=\mathcal M\setminus R$
the active set.
At each subsequent stage, reject all
active hypotheses satisfying
\begin{equation}
\label{eq:robertson-threshold}
P_i
\le
k\alpha
\min_{\substack{U\subseteq R\\|U|=k-1}}
w_i(A\cup U),
\qquad i\in A,
\end{equation}
and repeat until no further rejection occurs.
The minimum protects against uncertainty
about which earlier rejections concern
true null hypotheses by retaining every
possible set of $k-1$ rejected indices
in the weight calculation.

\paragraph{Connection with compatibility.}
Our candidate checks use the same retained
sets $U$, but impose different requirements.
For a compatible set $R$ with $|R|\ge k-1$
and candidate $i\in A$, write
\[
I_U=U\cup\{i\},
\qquad
S_U=A\cup U.
\]
By Proposition~\ref{prop:retained}, the
addition is accepted exactly when
\[
C_{S_U}(I_U)
=
\prod_{B:\,I_U\subseteq B\subseteq S_U}\phi_B
=1
\qquad
\text{for every }U\subseteq R,\quad |U|=k-1.
\]
Thus, generalized graphical testing checks
the candidate's own threshold in each
$S_U$, whereas compatibility checks local
rejection throughout the interval
$I_U\subseteq B\subseteq S_U$.

Weight monotonicity gives
\[
w_i(S_U)\le w_i(B),
\qquad I_U\subseteq B\subseteq S_U.
\]
Consequently, if the candidate satisfies
\eqref{eq:robertson-threshold} and
$w_i(S_U)>0$, it crosses its threshold
in every such $B$.
If also $U\subseteq J(S_U)$, all $k$
protected components cross in $S_U$,
and local propagation yields
$C_{S_U}(I_U)=1$.

This is a sufficient certificate, but
compatibility does not require a common
group of crossing components across
all intermediate intersections.
The candidate must cross in $I_U$,
which has exactly $k$ components,
but larger intersections may reject
through other groups of $k$ crossings.
Passing the smallest and largest
intersection tests alone therefore
does not generally establish compatibility.

The shared retained-set structure does
not imply rejection-set inclusion or
uniform power superiority.
Comparisons must also account for testing
orders and initialization conventions.
Section~\ref{sec:case-studies} illustrates
the resulting differences on common graphs.

\subsection{Weighted Generalized Holm through Compatibility}
\label{subsec:weighted-generalized-holm}

Weighted generalized Holm procedures
were developed by \citet{romanowolf2010}.
Here, we characterize their weighted
stepdown comparisons as necessary and
sufficient for compatibility of an
ordered prefix.

\paragraph{Local tests and ordering.}
Prespecify positive weights
\[
v_i>0,\qquad
\sum_{i\in\mathcal M}v_i=1.
\]
For every nonempty $S\subseteq\mathcal M$,
define
\[
v(S)=\sum_{i\in S}v_i,
\qquad
w_i(S)=\frac{v_i}{v(S)},\quad i\in S.
\]
For $|S|\ge k$, use the weighted
generalized Bonferroni test
\[
\phi_S
=
\mathbf{1}\left\{
\#\left\{
i\in S:
P_i\le\frac{k\alpha v_i}{v(S)}
\right\}\ge k
\right\},
\]
which has level $\alpha$ under marginal
validity and arbitrary dependence.

Order the hypotheses by $Q_i=P_i/v_i$,
using a fixed rule to resolve ties:
\[
Q_{i_1}\le\cdots\le Q_{i_m}.
\]
Write
\[
q_j=Q_{i_j},\qquad
u_j=v_{i_j},\qquad
R_r=\{i_1,\ldots,i_r\},
\quad R_0=\varnothing.
\]
Then
\[
\phi_S=1
\quad\Longleftrightarrow\quad
Q_{(k:S)}\le\frac{k\alpha}{v(S)},
\]
where $Q_{(k:S)}$ is the $k$th smallest
weighted $p$-value in $S$.

For $j=k,\ldots,m$, define
\[
L_j
=
\max_{\substack{U\subseteq R_{j-1}\\|U|=k-1}}
\sum_{i\in U}v_i,
\qquad
D_j=L_j+\sum_{\ell=j}^{m}u_\ell.
\]
Choose a maximizing set $U_j$ and let
\[
S_j=U_j\cup\{i_j,\ldots,i_m\}.
\]
Thus, $L_j$ is the sum of the $k-1$
largest weights among the hypotheses
preceding position $j$, and $v(S_j)=D_j$.
When $k=1$, take $U_j=\varnothing$
and $L_j=0$.

\begin{proposition}[Exact weighted prefix reduction]
\label{prop:weighted-holm}
For $k\le r\le m$, the prefix $R_r$ is
compatible if and only if
\begin{equation}
\label{eq:weighted-holm-critical}
q_j\le\frac{k\alpha}{D_j},
\qquad j=k,\ldots,r.
\end{equation}
\end{proposition}

\paragraph{Interpretation and stepdown rule.}
Among intersections whose $k$th member
in the specified ordering is $i_j$,
$S_j$ has the largest total weight.
Since the local threshold decreases
with total weight, it provides the
most demanding comparison for that position.

The largest compatible prefix is therefore
obtained by rejecting the first $k-1$
hypotheses in weighted-$p$ order and
then comparing
\[
\frac{P_{i_j}}{v_{i_j}}
\le
\frac{k\alpha}{D_j},
\qquad j=k,\ldots,m.
\]
Stop at the first failed comparison;
if none fails, reject all hypotheses.
A failure at position $j$ identifies
a nonrejected $H_{S_j}$ containing
$k$ indices from $R_j$, excluding
$R_j$ and every larger prefix.
Strong $k$-FWER control follows from
Theorem~\ref{thm:control}.

The connection with generalized stepdown
testing is explicit:
\[
\min_{\substack{U\subseteq R_{j-1}\\|U|=k-1}}
w_{i_j}\bigl(\{i_j,\ldots,i_m\}\cup U\bigr)
=
\frac{v_{i_j}}{D_j}.
\]
Thus, the retained-set minimum yields
the same critical comparison.
Our characterization establishes necessity
as well as sufficiency for prefix compatibility;
comparisons of complete procedures must
also align their initial rejection conventions.

\paragraph{Special cases.}
For $k=1$, $L_j=0$, giving
\[
P_{i_j}
\le
\alpha\frac{v_{i_j}}
{\sum_{\ell=j}^{m}v_{i_\ell}},
\]
which recovers normalized-weight Holm
\citep{holm1979simple,li2026weighted}.
For equal weights $v_i=1/m$,
\[
q_j=mP_{(j)},\qquad
D_j=\frac{m-j+k}{m},
\]
so the comparisons become
\begin{equation}
\label{eq:holm-critical}
P_{(j)}
\le
\frac{k\alpha}{m-j+k},
\qquad j=k,\ldots,m.
\end{equation}
These are the generalized Holm comparisons,
with automatic initial rejection of
the first $k-1$ hypotheses
\citep{lehmann2005generalizations}.

\paragraph{Numerical illustration.}
Let $m=5$, $k=2$, and $\alpha=0.05$, with
\[
\boldsymbol v=(0.10,0.30,0.20,0.25,0.15),
\qquad
\boldsymbol P=(0.002,0.015,0.020,0.040,0.090).
\]
The weighted $p$-values are already ordered:
\[
\boldsymbol Q=(0.020,0.050,0.100,0.160,0.600).
\]
After automatically rejecting $H_1$,
the procedure makes the following comparisons:
\begin{center}
\begin{tabular}{cccccc}
\toprule
$j$ & $q_j$ & $L_j$ & $D_j$
& $2\alpha/D_j$ & Action\\
\midrule
2 & 0.050 & 0.10 & 1.00 & 0.1000
& Reject $H_2$\\
3 & 0.100 & 0.30 & 0.90 & 0.1111
& Reject $H_3$\\
4 & 0.160 & 0.30 & 0.70 & 0.1429
& Stop\\
\bottomrule
\end{tabular}
\end{center}
The output is $R=\{1,2,3\}$.

At position 4, $U_4=\{2\}$ maximizes
the earlier weight, giving
\[
S_4=\{2,4,5\},
\qquad v(S_4)=0.70.
\]
Its second smallest weighted $p$-value
is $0.160>0.10/0.70$, so $\phi_{S_4}=0$.
Adding index 4 would place two elementary
rejections, indices 2 and 4, in this
nonrejected intersection and violate
compatibility.

\subsection{Ordered Testing with a Nonrejection Stopping Rule}
\label{subsec:finos}

\citet{finos2011k} study ordered testing
procedures that stop after a specified
number of nonrejections.
We formulate an arbitrary-dependence
version through local intersection tests
and establish its validity by compatibility.

\paragraph{Procedure and calibration.}
Prespecify the order $H_1,\ldots,H_m$
and an integer $J\ge1$.
Set
\begin{equation}
\label{eq:ordered-threshold}
n=k+J-1,\qquad
t=\frac{k\alpha}{n}.
\end{equation}
Examine hypotheses in this order,
rejecting $H_i$ when $P_i\le t$ and
otherwise recording a nonrejection.
Stop immediately at the $J$th nonrejection,
or after examining all hypotheses.
Unexamined hypotheses remain unrejected.

The parameter $J$ balances continuation
against the individual testing threshold:
a larger $J$ permits more nonrejections
before stopping but decreases $t$.

\paragraph{Local intersection tests.}
For each $S\subseteq\mathcal M$ with
$|S|\ge k$, let $L_n(S)$ contain the
first $\min\{|S|,n\}$ members of $S$
in the prespecified order.
Define
\begin{equation}
\label{eq:ordered-local-test}
\phi_S
=
\mathbf{1}\left\{
\sum_{i\in L_n(S)}
\mathbf{1}\{P_i\le t\}\ge k
\right\}.
\end{equation}
Thus, the intersection test requires
at least $k$ crossings among the first
$n$ components of $S$, or among all
its components if $|S|<n$.

These are weighted generalized Bonferroni
tests with weights $1/n$ on $L_n(S)$
and zero elsewhere.
For $\theta\in H_S$, Markov's inequality
and marginal validity give
\begin{equation}
\label{eq:ordered-local-validity}
\begin{aligned}
\Pr_\theta(\phi_S=1)
&\le
\frac{1}{k}
\sum_{i\in L_n(S)}
\Pr_\theta(P_i\le t)\\
&\le
\frac{|L_n(S)|t}{k}
\le
\frac{nt}{k}
=\alpha.
\end{aligned}
\end{equation}
No dependence assumption is needed.

\begin{proposition}[Compatibility of ordered stopping]
\label{prop:ordered-arbitrary-dependence}
Under marginal validity, the ordered
stopping procedure produces a rejection
set compatible with
\eqref{eq:ordered-local-test}.
It therefore strongly controls the
$k$-FWER at level $\alpha$ under
arbitrary dependence.
\end{proposition}

The denominator $k+J-1$ reflects the
counting argument in the proof:
the $k$th rejection within any intersection,
if reached, must occur among its first
$k+J-1$ components.
The local test protects this initial
segment.

\paragraph{Numerical illustration.}
Let $k=2$, $J=2$, and $\alpha=0.05$,
so
\[
n=3,\qquad
t=\frac{0.10}{3}\approx0.0333.
\]
Suppose the $p$-values in the prespecified
order are
\[
(P_1,\ldots,P_5)
=
(0.010,0.200,0.020,0.400,0.005).
\]
The procedure rejects $H_1$, does not
reject $H_2$, rejects $H_3$, and stops
at $H_4$, the second nonrejection.
Thus,
\[
R=\{1,3\}.
\]
Although $P_5<t$, $H_5$ remains unrejected
because it is not examined.
For every $S$ containing indices 1 and 3,
both belong to $L_3(S)$ and cross the
threshold, so $\phi_S=1$.

\paragraph{Connections and the role of ordering.}
When $J=1$, $t=\alpha$ and testing stops
at the first nonrejection, recovering
ordinary fixed-sequence testing.
This special case controls ordinary
FWER, a stronger guarantee than required
when $k>1$.
Indeed, if a true null exists and $i_0$
is its first index in the fixed order,
\[
\{V\ge1\}\subseteq\{P_{i_0}\le\alpha\},
\]
whose probability is at most $\alpha$.

The stopping procedure is one compatible
selection rule for the local tests
\eqref{eq:ordered-local-test}.
It need not coincide with sequential
addition using the same tests:
the stopping procedure terminates at
the $J$th nonrejection, whereas sequential
addition continues examining candidates
and accepts any addition that preserves
compatibility.

Here, the prespecified order is part
of the local-test definition through
$L_n(S)$.
Choosing that order from the same observed
$p$-values requires a separate validity
argument.
By contrast, once a valid family of
local tests has been fixed, the general
compatibility theorem permits a measurable
data-dependent ordering for elementary
selection.

\section{Illustrative Comparisons}
\label{sec:case-studies}

We compare the proposed procedure with
the generalized and augmented graphical
procedures of \citet{robertson2020graphical}
on a common weighting graph.
Two hypothetical configurations illustrate
differences in elementary decisions.
They establish possible rejection-set
relationships, rather than comparative power
or computational performance.

\subsection{Testing Problem and Comparison Rules}

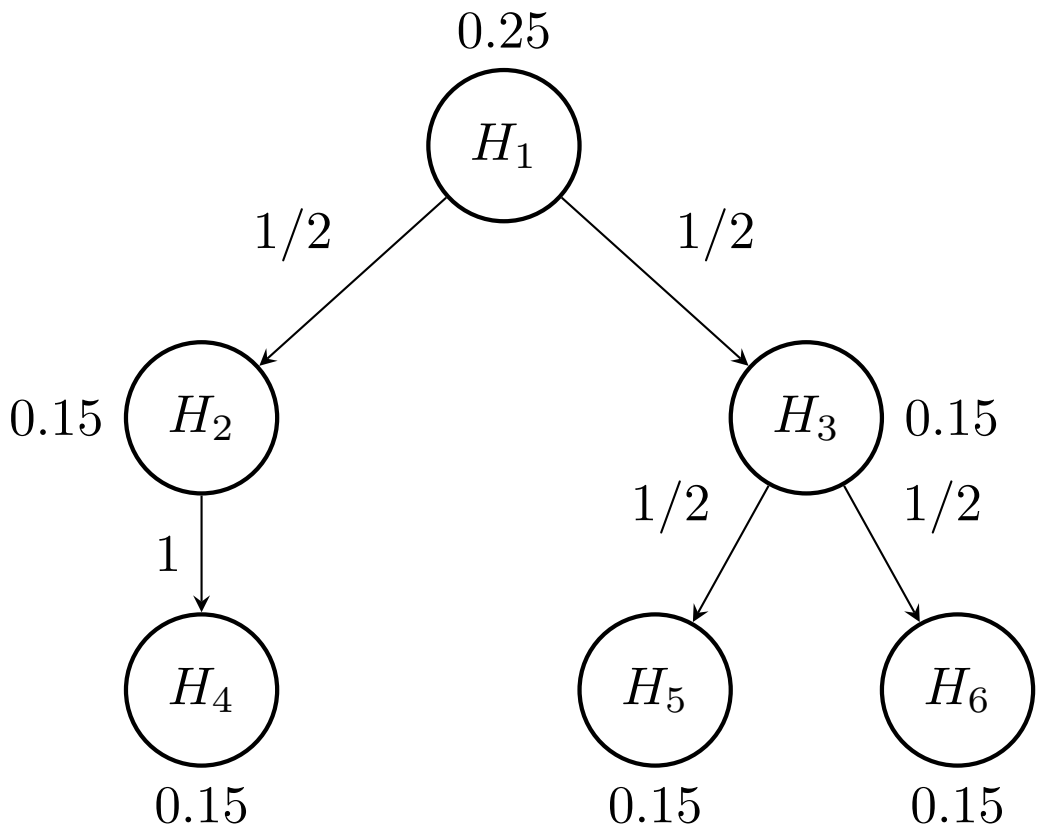
\begin{figure}[!htbp]
\centering
\begin{tikzpicture}[
    >=stealth,
    hypothesis/.style={
        circle, draw, thick,
        minimum size=10mm, inner sep=2pt
    },
    every node/.style={font=\small}
]
\node[hypothesis,label=above:{$0.25$}]
    (h1) at (0,0) {$H_1$};
\node[hypothesis,label=left:{$0.15$}]
    (h2) at (-2,-1.8) {$H_2$};
\node[hypothesis,label=right:{$0.15$}]
    (h3) at (2,-1.8) {$H_3$};
\node[hypothesis,label=below:{$0.15$}]
    (h4) at (-2,-3.6) {$H_4$};
\node[hypothesis,label=below:{$0.15$}]
    (h5) at (1,-3.6) {$H_5$};
\node[hypothesis,label=below:{$0.15$}]
    (h6) at (3,-3.6) {$H_6$};

\draw[->] (h1) -- node[above left] {$1/2$} (h2);
\draw[->] (h1) -- node[above right] {$1/2$} (h3);
\draw[->] (h2) -- node[left] {$1$} (h4);
\draw[->] (h3) -- node[above left] {$1/2$} (h5);
\draw[->] (h3) -- node[above right] {$1/2$} (h6);
\end{tikzpicture}
\caption{Common weighting graph for the comparisons.
Labels outside nodes give initial weights;
edge labels give transfer fractions.}
\label{fig:case-study-graph}
\end{figure}

Consider six hypotheses corresponding to
one primary endpoint ($H_1$), two key
secondary endpoints ($H_2,H_3$), and three
additional endpoints ($H_4,H_5,H_6$).
Assign initial weights
\[
\boldsymbol v
=(0.25,0.15,0.15,0.15,0.15,0.15)
\]
and transfer coefficients
\[
g_{12}=g_{13}=\frac12,\qquad
g_{24}=1,\qquad
g_{35}=g_{36}=\frac12,
\]
with all other coefficients zero.
Figure~\ref{fig:case-study-graph} displays
the graph.
These transfers express weighting priorities;
they do not require a parent hypothesis
to be rejected before its descendants.

Throughout, set $k=2$ and $\alpha=0.05$.
We use the following decision rules.

\begin{enumerate}
\item
\emph{Compatibility-based graphical testing.}
Apply Algorithm~\ref{alg:graphical-sequential-addition}
in increasing raw-$p$-value order, without
an additional eligibility restriction.
Local tests use thresholds $0.1w_i(S)$.

\item
\emph{Generalized graphical testing.}
Initially reject every hypothesis satisfying
$P_i\le0.1v_i$.
If fewer than two are rejected, stop
without optional additions.
Otherwise, with cumulative rejection set
$R$ and active set $A=\mathcal M\setminus R$,
reject all active hypotheses satisfying
\[
P_i\le
0.1\min_{u\in R}w_i(A\cup\{u\}),
\qquad i\in A.
\]
Update $R$ and $A$ and repeat until
no further rejection occurs.

\item
\emph{Augmented graphical testing.}
Run the ordinary graphical FWER procedure
at level $0.05$.
If any hypotheses remain, add one rejection:
select the active hypothesis minimizing
$P_i/w_i(A)$, using the weights after
the ordinary procedure terminates.
Stop after this addition.
\end{enumerate}

Resolve any ties by increasing hypothesis index.
All procedures use the same initial graph
and target error criterion, but retain
their stated initialization conventions.
In particular, compatibility-based testing
automatically accepts its first candidate,
whereas augmentation adds one rejection
to an ordinary FWER-controlling output.
These conventions are part of the
procedures being compared.

\subsection{Example 1: Different Elementary Decisions}
\label{subsec:case-study-one}

Take
\[
\boldsymbol P
=(0.024,0.018,0.014,0.060,0.040,0.006).
\]
The full-family thresholds and crossing set are
\[
0.1\boldsymbol v
=(0.025,0.015,0.015,0.015,0.015,0.015),
\qquad
J(\mathcal M)=\{1,3,6\}.
\]

\paragraph{Compatibility-based testing.}
The testing order is $6,3,2,1,5,4$.
Index 6 is accepted automatically.
Index 3 is then accepted because both
indices cross in the full graph and,
by weight monotonicity, in every
intersection containing $\{3,6\}$.

With $R=\{3,6\}$, candidate 2 requires
the certificates
\[
C_{\{1,2,3,4,5\}}(\{2,3\}),
\qquad
C_{\{1,2,4,5,6\}}(\{2,6\}).
\]
Both succeed.
For the first, if node 1 is retained,
indices 1 and 3 cross.
If node 1 is eliminated, nodes 2 and 3
each receive weight
\[
0.15+\frac12(0.25)=0.275
\]
and both cross.
For the second certificate, node 3 is
eliminated, so node 6 has weight at least
$0.15+\frac12(0.15)=0.225$ and crosses.
A second crossing is supplied by node 1
if retained, or by node 2 if node 1
is eliminated.
Thus, index 2 is accepted.

The remaining candidates are blocked
by the following pairs.
Weights and crossing sets follow increasing
index order within each intersection.
\begin{center}
\begin{tabular}{cccc}
\toprule
Candidate & Blocking intersection
& Subset weights & Crossing indices\\
\midrule
1 & $\{1,2\}$ & $(0.25,0.15)$ & $\{1\}$\\
5 & $\{2,5\}$ & $(0.275,0.2875)$ & $\{2\}$\\
4 & $\{2,4\}$ & $(0.275,0.15)$ & $\{2\}$\\
\bottomrule
\end{tabular}
\end{center}
Consequently,
\[
R_{\mathrm{comp}}=\{2,3,6\}.
\]

\paragraph{Generalized graphical testing.}
The initial comparisons reject $\{1,3,6\}$.
For every active index $i\in\{2,4,5\}$,
\[
\min_{u\in\{1,3,6\}}
w_i(\{2,4,5\}\cup\{u\})=0.15.
\]
Retaining node 1 prevents transfer to
node 2, retaining node 3 prevents transfer
to node 5, and active node 2 prevents
transfer to node 4.
None of the active $p$-values passes
the threshold $0.015$, giving
\[
R_{\mathrm{gen}}=\{1,3,6\}.
\]

\paragraph{Augmented graphical testing.}
Ordinary FWER testing rejects only $H_6$.
Its elimination transfers no weight,
so the procedure stops.
Among the remaining hypotheses, $H_3$
has the smallest weighted ratio:
\[
\frac{P_3}{w_3(A)}
=\frac{0.014}{0.15}\approx0.0933.
\]
It receives the additional rejection, yielding
\[
R_{\mathrm{aug}}=\{3,6\}.
\]

\paragraph{Interpretation.}
Compatibility-based and generalized testing
make three rejections but select different
hypotheses.
The distinction arises when assessing $H_2$:
generalized testing requires its own
$p$-value to pass the minimum-weight
threshold, whereas compatibility allows
other components to supply the required
crossings in larger intersections.
The certificate calculation verifies that
all newly activated constraints nevertheless
hold.
The two rejection sets are therefore
nonnested.

\subsection{Example 2: Augmentation Can Reject More}
\label{subsec:case-study-two}

Keep the same graph and calibration, but take
\[
\boldsymbol P
=(0.002,0.003,0.060,0.014,0.006,0.030).
\]

\paragraph{Compatibility-based testing.}
The testing order is $1,2,5,4,6,3$, and
\[
J(\mathcal M)=\{1,2,4,5\}.
\]
Weight monotonicity makes every subset
of this crossing set compatible, so
the first four candidates are accepted.

Candidate 6 is blocked by $\{1,6\}$:
\[
w(\{1,6\})=(0.25,0.225),
\qquad
0.1w(\{1,6\})=(0.025,0.0225).
\]
Only index 1 crosses.
Candidate 3 is similarly blocked by
$\{1,3\}$, whose weights are $(0.25,0.15)$.
Thus,
\[
R_{\mathrm{comp}}=\{1,2,4,5\}.
\]

\paragraph{Generalized graphical testing.}
The initial comparisons reject $\{1,2,4,5\}$.
The minimum retained-set weights for
active indices 3 and 6 are both $0.15$.
Neither passes the resulting threshold,
so
\[
R_{\mathrm{gen}}=\{1,2,4,5\}.
\]

\paragraph{Augmented graphical testing.}
Ordinary FWER testing initially rejects
indices 1, 2, and 5.
Their elimination leaves weights
$(0.275,0.425,0.15)$ on indices 3, 4,
and 6, respectively.
Since
\[
P_4=0.014\le0.05(0.425)=0.02125,
\]
$H_4$ is also rejected.
Ordinary testing then stops.

The remaining ratios are
\[
\frac{P_3}{w_3(A)}
=\frac{0.060}{0.275}\approx0.2182,
\qquad
\frac{P_6}{w_6(A)}
=\frac{0.030}{0.15}=0.2000.
\]
The augmentation step selects $H_6$, giving
\[
R_{\mathrm{aug}}=\{1,2,4,5,6\}.
\]

This set violates compatibility because
the nonrejected intersection $\{1,6\}$
contains two selected indices.
Its $2$-FWER guarantee instead follows
from augmentation.
Thus, compatibility is sufficient,
but not necessary, for strong error control.

\subsection{Summary of the Comparisons}

The final rejection sets are
\begin{center}
\begin{tabular}{lcc}
\toprule
Procedure & Example 1 & Example 2\\
\midrule
Compatibility-based graphical
& $\{2,3,6\}$ & $\{1,2,4,5\}$\\
Generalized graphical
& $\{1,3,6\}$ & $\{1,2,4,5\}$\\
Augmented graphical
& $\{3,6\}$ & $\{1,2,4,5,6\}$\\
\bottomrule
\end{tabular}
\end{center}

Example 1 shows that compatibility-based
and generalized graphical testing can
select different hypotheses and yield
nonnested rejection sets.
Across the two examples, compatibility-based
testing makes more rejections than the
specified augmented procedure in one
configuration and fewer in the other.
These differences reflect the distinct
decision rules: compatibility constrains
local intersection decisions, generalized
testing uses candidate-specific minimum-weight
thresholds, and augmentation adds a limited
number of rejections to an ordinary
FWER-controlling output.

All three procedures strongly control
the $2$-FWER under arbitrary dependence.
The examples distinguish their selection
mechanisms without establishing a uniform
power ordering.
Comparative power and practical runtime
performance remain questions for empirical
evaluation; the polynomial complexity
guarantee for forests is established
in Section~\ref{sec:tree-dp}.

\section{Concluding Remarks}
\label{sec:discussion}

We developed a compatibility-based framework
for constructing graphical multiple testing
procedures with strong $k$-FWER control.
Compatibility requires every nonrejected
intersection to contain at most $k-1$
selected indices, equivalently bounding
the associated closed-testing upper bound
on false rejections by $k-1$.
Valid local tests supply the error guarantee
simultaneously over all compatible sets.
The formulation requires neither elementary
$p$-values nor a particular test statistic;
dependence assumptions enter through
local validity.

For $k=1$, the unique largest compatible
set is the ordinary closed-testing
elementary rejection set.
For $k>1$, several inclusion-maximal
compatible sets may exist.
Sequential addition and ordered-prefix
selection provide explicit rules for
resolving these choices through scientific
priorities or observed evidence.
With the local-test family fixed, selecting
among compatible outputs using the data
preserves strong $k$-FWER control.

Our principal methodological and computational
developments concern graphical testing under
arbitrary dependence.
Graphical weights and transfer rules define
weighted generalized Bonferroni local tests,
while compatibility governs elementary
selection.
Weight monotonicity supports local
$k$-consonance and exact recursive pruning.
For directed forests, including fallback
chains and graphs with zero initial weights,
the nearest retained ancestor determines
each retained node's weight.
This representation yields an exact
polynomial-time dynamic program that
preserves the sequential-addition output.

The connections with existing procedures
clarify the role of elementary selection.
Weighted generalized Holm comparisons
characterize prefix compatibility, and
suitable local tests accommodate ordered
stopping rules.
Sequential addition in increasing-$p$ order
contains the Guo--Rao rank-based rejection
set for the same local tests, with strict
inclusion possible for graphical tests.
Comparisons with the procedures of
\citet{robertson2020graphical} demonstrate
different selection mechanisms and
potentially nonnested rejection sets.

Future work includes empirical evaluation
of power and computational performance,
and efficient implementations for graphs
with multiple parents or directed cycles.
The framework separates local validity,
elementary selection, and computation,
allowing each component to be developed
for different testing priorities and
graph structures.

\clearpage
\appendix
\section{Proofs}
\label{app:proofs}

\subsection{Proof of Theorem~\ref{thm:control}}
\label{app:proof-thm-control}

\begin{proof}
Fix $\theta\in\Theta$ and write
$T=T(\theta)$.
If $|T|<k$, then $k$ false rejections
are impossible.
Otherwise, compatibility applied to
$S=T$ gives
\[
\{|R\cap T|\ge k\}
\subseteq
\{\phi_T=1\}.
\]
Since $\theta\in H_T$,
\[
\Pr_\theta\{|R\cap T|\ge k\}
\le
\Pr_\theta(\phi_T=1)
\le\alpha.
\]
The bound holds for every $\theta\in\Theta$,
establishing strong control.
\end{proof}

\subsection{Proof of Proposition~\ref{prop:incremental}}
\label{app:proof-prop-incremental}

\begin{proof}
Necessity follows because every set in
\eqref{eq:incremental-check} contains
exactly $k$ indices from $R\cup\{i\}$.

For sufficiency, take any $S$ with
$|S\cap(R\cup\{i\})|\ge k$.
If $|S\cap R|\ge k$, compatibility of $R$
already gives $\phi_S=1$.
Otherwise, the addition raises the count
to $k$ only if
\[
i\in S,\qquad |S\cap R|=k-1,
\]
and \eqref{eq:incremental-check} gives
$\phi_S=1$.
\end{proof}

\subsection{Proof of Corollary~\ref{cor:sequential}}
\label{app:proof-cor-sequential}

\begin{proof}
The empty initial set is compatible.
Every accepted addition preserves
compatibility, and every skipped addition
leaves the set unchanged.
Thus, $R^{(m)}$ is compatible, and
Theorem~\ref{thm:control} applies.
\end{proof}

\subsection{Proof of Proposition~\ref{prop:sequential-maximality}}
\label{app:proof-prop-sequential-maximality}

\begin{proof}
Every accepted addition preserves
compatibility, so $R_{\mathrm{seq}}$
is compatible.

Fix any omitted index $i\notin R_{\mathrm{seq}}$,
and let $Q$ denote the rejection set
immediately before $i$ was examined.
Since $i$ was skipped, some subset
$S\subseteq\mathcal M$ satisfies
\[
\phi_S=0,
\qquad
|S\cap(Q\cup\{i\})|\ge k.
\]
Compatibility of $Q$ implies
$|S\cap Q|\le k-1$.
Consequently,
\[
i\in S,
\qquad
|S\cap Q|=k-1.
\]
Accepted indices are never removed,
so $Q\subseteq R_{\mathrm{seq}}$ and
\[
|S\cap(R_{\mathrm{seq}}\cup\{i\})|\ge k.
\]
Thus, $R_{\mathrm{seq}}\cup\{i\}$
violates the constraint imposed by
$\phi_S=0$.
Any larger set containing this union
violates the same constraint.
Hence no strict superset of
$R_{\mathrm{seq}}$ is compatible.
\end{proof}

\subsection{Proof of Proposition~\ref{prop:recovery-closure}}
\label{app:proof-prop-recovery-closure}

\begin{proof}
Let $Q$ be the current compatible rejection
set and let $i\notin Q$ be the next candidate.

If $i\in R_{\mathrm{closed}}$, then
\[
\phi_S=1
\qquad
\text{for every }S\subseteq\mathcal M
\text{ containing }i.
\]
For any nonempty $S\subseteq\mathcal M$
with
\[
|S\cap(Q\cup\{i\})|\ge1,
\]
either $i\in S$, in which case
$\phi_S=1$ by $i\in R_{\mathrm{closed}}$,
or $i\notin S$, in which case
\[
|S\cap Q|
=
|S\cap(Q\cup\{i\})|
\ge1
\]
and $\phi_S=1$ by compatibility of $Q$.
Thus, $Q\cup\{i\}$ is compatible,
so $i$ is added.

If $i\notin R_{\mathrm{closed}}$, there
exists $S\subseteq\mathcal M$ with
$i\in S$ and $\phi_S=0$.
At order $k=1$, compatibility requires
a nonrejected intersection to contain
no elementary rejections.
Since
\[
|S\cap(Q\cup\{i\})|\ge1,
\]
adding $i$ violates this requirement.
Hence $i$ is skipped.

Thus, each index is added if and only
if it belongs to $R_{\mathrm{closed}}$,
independently of its position in the ordering.
\end{proof}

\subsection{Proof of Corollary~\ref{cor:prefix-control}}
\label{app:proof-cor-prefix-control}

\begin{proof}
The selected prefix is compatible by
definition.
Apply Theorem~\ref{thm:control}.
\end{proof}

\subsection{Proof of Proposition~\ref{prop:graphical-local-validity}}
\label{app:proof-prop-graphical-local-validity}

\begin{proof}
Under $H_S$, all component nulls in $S$
are true, so
\[
\mathbb E_\theta[c(S)]
\le
k\alpha\sum_{i\in S}w_i(S)
\le k\alpha.
\]
Here the probability bound remains valid
if a threshold exceeds one.
Markov's inequality gives
\[
\Pr_\theta(\phi_S=1)
=
\Pr_\theta\{c(S)\ge k\}
\le
\frac{\mathbb E_\theta[c(S)]}{k}
\le\alpha.
\]
\end{proof}

\subsection{Proof of Corollary~\ref{cor:graphical-control}}
\label{app:proof-cor-graphical-control}

\begin{proof}
The empty rejection set is compatible.
By Proposition~\ref{prop:incremental},
every accepted addition preserves
compatibility.
The final set is therefore compatible
with the level-$\alpha$ local tests of
Proposition~\ref{prop:graphical-local-validity}.
Apply Theorem~\ref{thm:control}.
\end{proof}

\subsection{Proof of Proposition~\ref{prop:retained}}
\label{app:proof-prop-retained}

\begin{proof}
By Proposition~\ref{prop:incremental},
adding $i$ preserves compatibility
if and only if
\[
\phi_B=1
\qquad
\text{for every }B\subseteq\mathcal M
\text{ satisfying }
i\in B,\quad |B\cap R|=k-1.
\]
We partition these required subsets
according to $U=B\cap R$.

Fix $U\subseteq R$ with $|U|=k-1$.
Then
\[
i\in B,\quad B\cap R=U
\quad\Longleftrightarrow\quad
U\cup\{i\}\subseteq B
\subseteq(\mathcal M\setminus R)\cup U.
\]
The lower bound requires $B$ to contain
the candidate and every index in $U$;
the upper bound excludes all other
current rejections.
Consequently,
\[
C_{S_U}(I_U)
=
\prod_{\substack{B\subseteq\mathcal M\\
                 i\in B,\ B\cap R=U}}
\phi_B.
\]
This certificate equals one exactly
when all required local tests in this
group reject.
Requiring it for every $U$ therefore
checks all newly activated constraints,
establishing the equivalence.
\end{proof}

\subsection{Proof of Proposition~\ref{prop:propagation}}
\label{app:proof-prop-propagation}

\begin{proof}
Since $\phi_S=1$, the crossing set
$J(S)$ contains at least $k$ indices.
Fix $I\subseteq J(S)$ with $|I|=k$,
and consider any $B$ with
$I\subseteq B\subseteq S$.
For each $l\in I$, membership in $J(S)$
and weight monotonicity give
\[
w_l(B)\ge w_l(S)>0,
\qquad
P_l\le k\alpha w_l(S)
     \le k\alpha w_l(B).
\]
Hence every index in $I$ also belongs
to $J(B)$, so
\[
I\subseteq J(B),
\qquad
|J(B)|\ge |I|=k.
\]
The local test therefore rejects $H_B$.
Since $B$ was arbitrary, $I$ is a
witness block for $S$.
\end{proof}

\subsection{Proof of Proposition~\ref{prop:recursive-certification}}
\label{app:proof-prop-recursive-certification}

\begin{proof}
We use induction on $|S\setminus I|$.

If $S=I$, then $C_I(I)=\phi_I$.
If $\phi_I=0$, the algorithm returns zero
at its first stopping rule.
If $\phi_I=1$, all $k$ indices in $I$
belong to $J(I)$, so the algorithm returns
one at its second stopping rule.
Thus, the result holds when $S=I$.

Now suppose $I\subsetneq S$ and the result
holds for smaller values of $|S\setminus I|$.
We first establish the identity
\begin{equation}
\label{eq:certificate-recursion}
C_S(I)
=
\phi_S
\prod_{j\in S\setminus I}
C_{S\setminus\{j\}}(I).
\end{equation}
For each $j\in S\setminus I$,
\[
C_{S\setminus\{j\}}(I)
=
\prod_{B:\,I\subseteq B\subseteq S\setminus\{j\}}
\phi_B.
\]
Every factor in this product corresponds
to a proper subset of $S$ containing $I$.
Conversely, every $B$ with
$I\subseteq B\subsetneq S$ omits at least
one $j\in S\setminus I$, so $\phi_B$
appears in at least one of these products.
Together with $\phi_S$, the right-hand
side of \eqref{eq:certificate-recursion}
therefore contains exactly the required
factors, possibly with repetitions.
Since $\phi_B\in\{0,1\}$, repeated factors
do not change the product.

If $\phi_S=0$, then $C_S(I)=0$,
justifying the first stopping rule.
If $I\subseteq J(S)$, Proposition~\ref{prop:propagation}
gives
\[
\phi_B=1
\qquad
\text{for every }I\subseteq B\subseteq S.
\]
Hence $C_S(I)=1$, justifying the second
stopping rule.

Otherwise, $\phi_S=1$ and the algorithm
recursively evaluates
$C_{S\setminus\{j\}}(I)$ for
$j\in S\setminus I$.
Each is computed exactly by the induction
hypothesis.
Equation~\eqref{eq:certificate-recursion}
then implies that $C_S(I)=0$ if any
of these smaller certificates equals zero,
and $C_S(I)=1$ if all equal one.
The algorithm returns precisely these
values, completing the induction.
\end{proof}

\subsection{Proof of Corollary~\ref{cor:recursive-equivalence}}
\label{app:proof-cor-recursive-equivalence}

\begin{proof}
Proposition~\ref{prop:recursive-certification}
gives exact certificate values, and
Proposition~\ref{prop:retained} gives
the same acceptance criterion as direct
compatibility checking.
Induction over the testing order proves
equality of the rejection sets.
Apply Corollary~\ref{cor:graphical-control}.
\end{proof}

\subsection{Proof of Lemma~\ref{lem:tree-ancestor-weight}}
\label{app:proof-lem-tree-ancestor-weight}

\begin{proof}
First suppose $a=a_S(j)\ne0$ and write
the unique path from $a$ to $j$ as
\[
a=t_0\longrightarrow t_1
\longrightarrow\cdots\longrightarrow t_r=j.
\]
By the definition of the nearest retained
ancestor,
\[
t_1,\ldots,t_{r-1}\notin S.
\]
Since $a$ is retained, its weight is
not transferred along this path.
Eliminating the intermediate nodes
successively gives accumulated weights
\[
z_1=v_{t_1},
\qquad
z_\ell=v_{t_\ell}
+g_{t_{\ell-1},t_\ell}z_{\ell-1},
\quad \ell=2,\ldots,r.
\]
Expanding the recursion yields
\[
w_j(S)=z_r
=
\sum_{\ell=1}^{r}
v_{t_\ell}
\prod_{u=\ell}^{r-1}
g_{t_u,t_{u+1}}
=
\omega_j(a).
\]

If $a_S(j)=0$, take
$t_1,\ldots,t_r=j$ to be the path
from the root to $j$.
All strict ancestors on this path
are eliminated, and the same recursion
gives $w_j(S)=\omega_j(0)$.

No node outside this ancestral path
can transfer weight to $j$, because
edges point from parents to children
and each node has at most one parent.
Thus, these calculations account for
every contribution to $w_j(S)$.
\end{proof}

\subsection{Proof of Proposition~\ref{prop:tree-dp-recursion}}
\label{app:proof-prop-tree-dp-recursion}

\begin{proof}
Fix $j$, $a$, and $b$.
Every retained subset $S\subseteq\mathcal T_j$
has a unique decomposition
\[
S=
(S\cap\{j\})
\cup
\bigcup_{c\in\operatorname{ch}(j)}S_c,
\qquad
S_c=S\cap\mathcal T_c.
\]
The sets in this union are disjoint.
We consider two cases.

\emph{Case 1: $j\notin S$.}
Each child subtree inherits ancestor
state $a$, so
\[
c_j^a(S)
=
\sum_{c\in\operatorname{ch}(j)}c_c^a(S_c),
\qquad
|S\cap C|
=
\sum_{c\in\operatorname{ch}(j)}|S_c\cap C|.
\]
Writing $b_c=c_c^a(S_c)$, the largest
possible value of $|S\cap C|$ subject
to $c_j^a(S)=b$ is
\[
\max_{\substack{
b_c\in\{0,\ldots,k-1\}\\
\sum_c b_c=b}}
\sum_{c\in\operatorname{ch}(j)}F_c^a(b_c)
=
A_j^a(b).
\]
The equality holds because, conditional
on ancestor state $a$, choices in distinct
child subtrees do not affect one another.

\emph{Case 2: $j\in S$.}
Node $j$ contributes $d_j(a)$ crossings
and $\mathbf{1}\{j\in C\}$ proposed
rejections.
It becomes the nearest retained ancestor
above each child subtree, giving
\[
c_j^a(S)
=
d_j(a)+
\sum_{c\in\operatorname{ch}(j)}c_c^j(S_c),
\]
and
\[
|S\cap C|
=
\mathbf{1}\{j\in C\}
+
\sum_{c\in\operatorname{ch}(j)}|S_c\cap C|.
\]
If $b<d_j(a)$, this case is impossible.
Otherwise, maximizing over the child
subsets with total crossing count
$b-d_j(a)$ gives
\[
\mathbf{1}\{j\in C\}
+
B_j\bigl(b-d_j(a)\bigr).
\]

Taking the maximum over these two
exhaustive cases yields
\eqref{eq:tree-dp-recursion}.
Unattainable crossing counts have value
$-\infty$, consistently with the state
definition.
\end{proof}

\subsection{Proof of Theorem~\ref{thm:tree-dp-compatibility}}
\label{app:proof-thm-tree-dp-compatibility}

\begin{proof}
The subtree recursion and root combination
give
\[
F(b)
=
\max_{\substack{S\subseteq\mathcal M\\
                 c(S)=b}}
|S\cap C|,
\qquad b=0,\ldots,k-1.
\]
Thus, $F(b)\ge k$ for some $b<k$
if and only if an intersection contains
at least $k$ proposed rejections but
has fewer than $k$ crossings.
This is exactly a violation of
compatibility.
\end{proof}

\subsection{Proof of Corollary~\ref{cor:tree-dp-control}}
\label{app:proof-cor-tree-dp-control}

\begin{proof}
Write the common testing order as
$i_1,\ldots,i_m$.
Let $R_t^{\mathrm{DP}}$ and
$R_t^{\mathrm{seq}}$ denote the rejection
sets after examining the first $t$
candidates under the dynamic-programming
and original implementations, respectively.

Initially,
\[
R_0^{\mathrm{DP}}
=
R_0^{\mathrm{seq}}
=
\varnothing.
\]
Suppose
$R_{t-1}^{\mathrm{DP}}
=R_{t-1}^{\mathrm{seq}}=R$.
Both implementations consider the same
proposed set
\[
C=R\cup\{i_t\}.
\]
If $|C|<k$, both accept the addition.
Otherwise, Theorem~\ref{thm:tree-dp-compatibility}
gives
\[
C\text{ is compatible}
\quad\Longleftrightarrow\quad
F_C(b)\le k-1
\text{ for every }b=0,\ldots,k-1,
\]
where $F_C$ is the root-combined vector
calculated for $C$.
Thus, both implementations accept or
skip $i_t$ together, yielding
\[
R_t^{\mathrm{DP}}=R_t^{\mathrm{seq}}.
\]
Induction establishes equality at $t=m$.

Strong $k$-FWER control then follows
from Corollary~\ref{cor:graphical-control}.
A unit-transfer fallback chain satisfies
the directed-forest assumptions and is
therefore covered by the result.
\end{proof}

\subsection{Proof of Proposition~\ref{prop:guorao-compatible}}
\label{app:proof-prop-guorao-compatible}

\begin{proof}
Take any $S$ with
$|S\cap R_{\mathrm{GR}}|\ge k$.
Choose $I\subseteq S\cap R_{\mathrm{GR}}$
with $|I|=k$, and let $i^\star\in I$
have the largest $p$-value in $I$.
Then
\[
P_{(k:S)}\le P_{i^\star}.
\]
Since $i^\star\in R_{\mathrm{GR}}$,
the rule \eqref{eq:guorao-rule}
requires $\phi_S=1$.
This proves compatibility.
Strong control follows from
Theorem~\ref{thm:control}.
\end{proof}

\subsection{Proof of Proposition~\ref{prop:guorao-inclusion}}
\label{app:proof-prop-guorao-inclusion}

\begin{proof}
Fix the data and an ordering
\[
P_{i_1}\le\cdots\le P_{i_m}.
\]
Take $i=i_j\in R_{\mathrm{GR}}$,
and let $Q$ be the compatible rejection
set immediately before $i$ is considered.
Every $\ell\in Q$ precedes $i$ and
therefore satisfies
\[
P_\ell\le P_i.
\]

Suppose adding $i$ is prohibited.
By Proposition~\ref{prop:incremental},
there exists an intersection $S$ such that
\[
i\in S,\qquad
|S\cap Q|=k-1,\qquad
\phi_S=0.
\]
The $k$ indices in
\[
(S\cap Q)\cup\{i\}
\]
all have $p$-values no larger than $P_i$.
Hence
\[
P_{(k:S)}\le P_i.
\]
The intersection $S$ is therefore one
of those required by
\eqref{eq:guorao-rule} for rejecting $H_i$.
Since $i\in R_{\mathrm{GR}}$, it must
satisfy $\phi_S=1$, a contradiction.

Thus, every member of $R_{\mathrm{GR}}$
is accepted when considered and remains
in the final sequential rejection set.
The argument permits ties because it
uses only non-strict inequalities.
\end{proof}

\subsection{Proof of Proposition~\ref{prop:weighted-holm}}
\label{app:proof-prop-weighted-holm}

\begin{proof}
Suppose $R_r$ is compatible.
For each $j=k,\ldots,r$, choose $U_j$
attaining the maximum defining $L_j$
and set
\[
S_j=U_j\cup\{i_j,\ldots,i_m\}.
\]
Then
\[
|S_j\cap R_r|\ge k,\qquad
v(S_j)=D_j,\qquad
Q_{(k:S_j)}=q_j.
\]
Compatibility requires $\phi_{S_j}=1$,
giving $q_j\le k\alpha/D_j$.

Conversely, suppose
\eqref{eq:weighted-holm-critical} holds.
Take any $S$ with $|S\cap R_r|\ge k$,
and let $i_j$ be its $k$th member in
the specified global ordering.
Then $k\le j\le r$.
Exactly $k-1$ members of $S$ precede
position $j$, and their total weight
is at most $L_j$.
The remaining members belong to
$\{i_j,\ldots,i_m\}$.
Consequently,
\[
v(S)\le D_j,
\qquad
Q_{(k:S)}
=q_j
\le\frac{k\alpha}{D_j}
\le\frac{k\alpha}{v(S)}.
\]
Thus, $\phi_S=1$, establishing compatibility.
The argument remains valid with tied
weighted $p$-values, using their positions
in the specified ordering.
\end{proof}

\subsection{Proof of Proposition~\ref{prop:ordered-arbitrary-dependence}}
\label{app:proof-prop-ordered-arbitrary-dependence}

\begin{proof}
Let $R$ be the output and consider any
$S$ with $|S\cap R|\ge k$.
Let $i^\star$ be the $k$th member of
$S\cap R$ in the testing order.

Since $i^\star$ is rejected, every
preceding hypothesis has been examined,
and fewer than $J$ nonrejections have
occurred before it.
Within $S$, exactly $k-1$ rejected
indices precede $i^\star$.
Every other preceding member of $S$
is a nonrejection.
Consequently, the position of $i^\star$
within $S$ is at most
\[
(k-1)+(J-1)+1=n.
\]
The first $k$ rejected members of $S$
therefore belong to $L_n(S)$.
Each satisfies $P_i\le t$, so
\[
\sum_{i\in L_n(S)}
\mathbf{1}\{P_i\le t\}\ge k.
\]
Hence $\phi_S=1$, establishing compatibility.
The conclusion follows from
\eqref{eq:ordered-local-validity}
and Theorem~\ref{thm:control}.
\end{proof}

\newpage

\bibliographystyle{plainnat}
\bibliography{ref_mcp}

\end{document}